\documentclass[aps,twocolumn,amssymb,superscriptaddress,prl,reprint]{revtex4-2}
\usepackage[final]{changes}
\usepackage[colorlinks=true,citecolor=blue,linkcolor=blue,urlcolor=blue]{hyperref}
\usepackage{amsmath}
\usepackage{amssymb}
\usepackage{bbm}
\usepackage{xcolor}
\usepackage{graphicx}
\usepackage{dcolumn}
\usepackage{bm}
\usepackage{hyperref}
\usepackage{appendix}
\usepackage{diagbox}
\usepackage{booktabs}

\begin{document}

\title{Nonreciprocity-Enabled Dynamical Remote Charging of Quantum Batteries}

\date{\today}

\author{Jun-Cong Zheng}
\email{These authors contributed equally to this work.}
\affiliation{Center for Theoretical Physics, School of Physics and Optoelectronic Engineering, Hainan University, Haikou 570228, China}

\author{Zhi-Guang Lu}
\email{These authors contributed equally to this work.}
\affiliation{School of Physics and Institute for Quantum Science and Engineering, Huazhong University of Science and Technology and Wuhan institute of quantum technology, Wuhan, 430074, China}

\author{Xin-You L{\"u}}
\email{xinyoulu@hust.edu.cn}
\affiliation{School of Physics and Institute for Quantum Science and Engineering, Huazhong University of Science and Technology and Wuhan institute of quantum technology, Wuhan, 430074, China}

\author{Yong Li}
\email{yongli@hainanu.edu.cn}
\affiliation{Center for Theoretical Physics, School of Physics and Optoelectronic Engineering, Hainan University, Haikou 570228, China}

\begin{abstract}
	Efficient remote charging is essential for quantum batteries in distributed quantum technologies, yet propagation delays in long-distance architectures introduce non-Markovian energy exchange, leading to persistent charger–battery oscillations and inefficient energy storage. Here, we investigate waveguide-mediated remote quantum charging of a three-level quantum battery by a two-level charger through reciprocal and nonreciprocal interactions. By deriving analytical solutions of the delayed charging dynamics, we uncover the optimal conditions governing remote charging performance and reveal distinct charging behaviors in the two kinds of interactions. We show that energy oscillations in reciprocal interactions with finite propagation delays severely suppress extractable work in the long-distance regime, whereas nonreciprocity enables faster and more effective remote charging, becoming essential for realizing useful quantum energy storage. Furthermore, in the absence of waveguide losses, the  charging efficiency under nonreciprocal interactions remains independent of the charging distance. After charging, the stored energy is preserved in a metastable state, where dominant radiative decay channels are suppressed, thereby extending the storage lifetime. Our work reveals nonreciprocity as a key mechanism for overcoming distance-induced limitations in quantum energy transfer and storage.
\end{abstract}

\maketitle

\textit{Introduction}—Quantum batteries (QBs), functioning as energy-storing and energy-converting devices at the atomic scale, have recently attracted significant attention \cite{RevModPhys.96.031001,PhysRevE.87.042123,PhysRevLett.118.150601,PhysRevLett.128.140501,PhysRevB.99.205437,binder2015quantacell,PhysRevB.99.035421,PhysRevLett.111.240401,PhysRevLett.122.210601,PhysRevApplied.14.024092,PhysRevLett.131.030402,bhattacharjee2021quantum,PhysRevLett.132.090401,PhysRevLett.134.180401,fbv7-m7sd,hymas2026superextensive, ferraro2026opportunities,43n6-rnj3,zg87-t4y5,4rp7-s37c,tq5r-9gnv}.
They are expected to outperform their classical counterparts by enabling faster and more efficient charging processes \cite{RevModPhys.91.025001}, supported by quantum resources such as entanglement \cite{PhysRevLett.122.047702,PhysRevResearch.5.013155}, quantum optimal control \cite{rodriguez2024optimal,PhysRevA.107.032218}, and quantum catalysis \cite{PhysRevA.107.042419}.
The most fundamental theoretical model of a QB employs two-level systems (TLSs), which serve as minimal and exactly solvable quantum models \cite{PhysRevB.98.205423}. However, TLS-based QBs where the stored excitation resides in an excited state directly coupled to the environment can experience significant energy leakage through dissipation and decoherence \cite{PhysRevLett.120.117702,PhysRevA.97.022106,PhysRevA.100.043833}, which severely limits their energy-storage lifetimes. To mitigate this limitation, QBs based on three-level systems have been proposed to achieve long-lived energy retention  \cite{RevModPhys.89.015006,PhysRevE.100.032107,PhysRevB.109.235432,dou2022highly, hu2022optimal,PhysRevResearch.6.023091}. Nevertheless, these three-level QB schemes have mainly been considered for local charging, while their extension to remote charging architectures has received less attention.

With the rapid development of quantum information and quantum networks, quantum systems are evolving toward spatially separated and distributed architectures \cite{kimble2008quantum,cacciapuoti2019quantum,RevModPhys.95.045006}. In such settings, quantum nodes typically interact over long distances. However,  the spatial separation
between energy sources and working nodes fundamentally constrains energy transfer via direct coupling or local driving \cite{kimble2008quantum,wehner2018quantum}. Furthermore, studies in quantum thermodynamics reveal that local control at the microscopic scale incurs non-negligible energy costs \cite{PhysRevE.86.040106, PhysRevLett.115.130501}, and frequent local operations reduce overall efficiency \cite{PhysRevD.78.045006,goold2016role}, thereby highlighting the necessity of nonlocal energy supply mechanisms. To address these problems, several approaches have been developed to realize long-distance energy transfer by exploiting specially  quantum states, such as bound \cite{PhysRevLett.132.090401,PhysRevLett.134.180401} and dark states \cite{43n6-rnj3}. While these approaches provide effective routes for energy localization and long-range transfer, they rely on specific state-engineering conditions. For more general remote QB architectures involving dynamical energy transfer, finite propagation times can introduce non-Markovian effects and delayed energy exchange, which may significantly modify the charging dynamics and storage performance. The impact of such delay-induced dynamics on the charging efficiency and extractable work of QBs remains insufficiently explored.

Since delayed energy exchange originates from bidirectional energy propagation between spatially separated quantum systems, directional control of energy transport through nonreciprocity provides a promising strategy within the framework of chiral quantum optics \cite{lodahl2017chiral,PhysRevLett.121.153601,PhysRevLett.120.023601,PhysRevA.109.063709,PhysRevA.111.043717,scheucher2016quantum,hurst2018nonreciprocal,zhang2018thermal,PhysRevX.5.021025,fbv7-m7sd,PhysRevLett.116.093601,fn1b-2m9g}. Recent advances have extended this concept to QBs, demonstrating that engineered nonreciprocal interactions can enhance charging performance \cite{PhysRevLett.132.210402,PhysRevLett.77.4728,PhysRevLett.112.133904}. However, whether nonreciprocity can overcome propagation-delay-induced limitations in remote QB charging remains unclear.

\begin{figure}[htbp]
	\centering
	\resizebox{1\columnwidth}{!}{
		\includegraphics{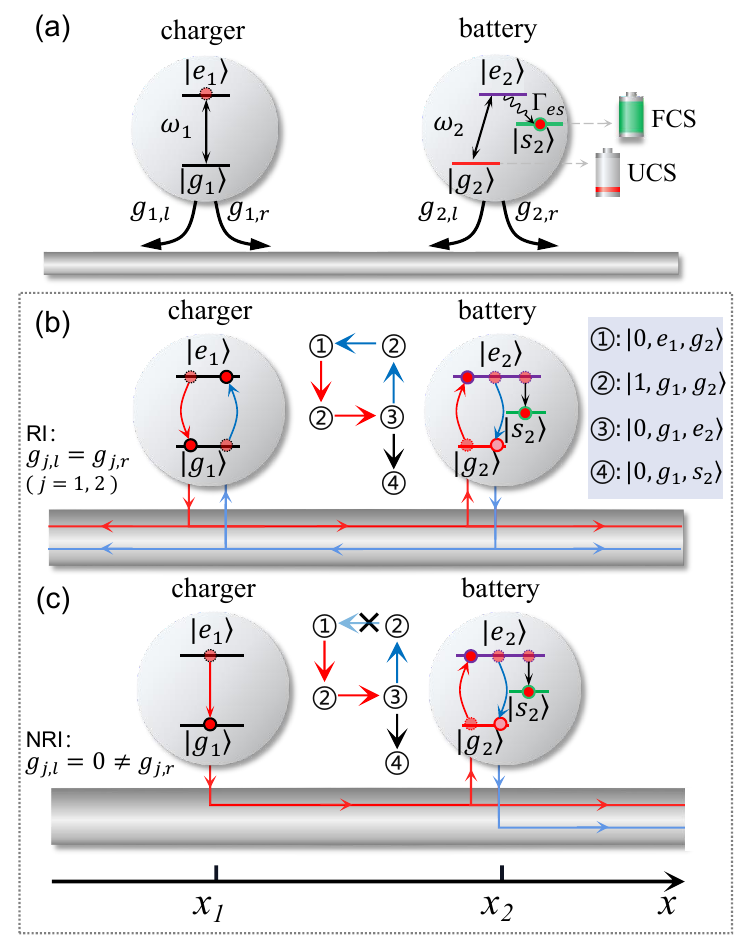}}
	\vspace{-10pt}
	\renewcommand\figurename{\textbf{FIG.}}
	\caption[1]{(a) Schematic diagram of the system. A two-level quantum charger is coupled to the waveguide at position $x_1$, while a three-level QB is coupled to the same waveguide at position $x_2$. The QB undergoes an irreversible decay from $\lvert e_2\rangle$ to the metastable state $\lvert s_2\rangle$ with rate $\Gamma_{es}$ through an additional Markovian reservoir. The ground state $\lvert g_2\rangle$ and the metastable state $\lvert s_2\rangle$ represent the uncharged state (UCS) and the fully charged state (FCS), respectively. The dashed box indicates the energy transfer pathways. Red and blue arrows denote the photon propagation directions in the waveguide, and the red dot represents the electron. 
		(b) The RI case with $g_{j,l}=g_{j,r}$ $(j=1,2)$. 
		(c) The NRI case with $g_{j,l}=0\neq g_{j,r}$. 
		The states $\{\lvert n,A_j,B_j\rangle\}$ form a product basis, where $\lvert n\rangle$ denotes the photon-number state of the waveguide, and $\lvert A_j\rangle$ and $\lvert B_j\rangle$ denote the internal states of the two atoms, with $\lvert A_j\rangle,\lvert B_j\rangle\in\{\lvert g_j\rangle,\lvert e_j\rangle,\lvert s_j\rangle\}$.
	}
	\label{fig.1}
\end{figure}

In this work, we investigate remote quantum charging mediated by a waveguide, where a TLS serves as the charger and a three-level system acts as the QB. By storing the transferred energy in a metastable state of the QB, long-lived energy retention can be achieved after the charging process, avoiding undesired energy oscillations between charged and discharged states commonly arising from coherent dynamics in two-level QBs \cite{PhysRevLett.120.117702, PhysRevE.99.052106, PhysRevB.99.205437}. 
We consider two types of waveguide-mediated interactions between the charger and the QB. The first is reciprocal interaction (RI), where symmetric coupling to the left- and right-propagating modes leads to bidirectional energy exchange. The second is nonreciprocal interaction (NRI), where directional coupling enables unidirectional energy transfer from the charger to the QB. By deriving analytical solutions of the delayed dynamics, we reveal the optimal charging conditions in both types. Compared with RI, NRI overcomes the limitations imposed by finite propagation delays and enables efficient long-distance charging with enhanced extractable work. Moreover, in the absence of waveguide losses, the steady-state charging efficiency under NRI remains independent of the charging distance. Our work reveals that NRI becomes essential for effective quantum energy storage when propagation delays cannot be neglected.

\textit{The model and Hamiltonian}—As shown in Fig.~\ref{fig.1}(a), a two-level quantum charger with energy splitting $\omega_1$  ($\hbar=1$) is  coupled to the left- and right-propagating modes of a waveguide at position $x_1$, with  coupling strengths $g_{1,l}$ and $g_{1,r}$, respectively.
The three-level QB supports the transition $\lvert g_2\rangle \leftrightarrow \lvert e_2\rangle$ (with energy splitting $\omega_2$), which is  coupled to the left- and right-propagating modes of the waveguide at position $x_2$, with coupling strengths $g_{2,l}$ and $g_{2,r}$, respectively.
Meanwhile, the charging channel $\lvert e_2\rangle \rightarrow \lvert s_2\rangle$, with energy splitting $\omega_2 - \omega_s$ (where $\omega_s$ denotes the energy of state $\lvert s_2\rangle$ relative to the ground state $\lvert g_2\rangle$), is coupled to an additional Markovian reservoir (not shown) with decay rate $\Gamma_{es}$, giving rise to an irreversible decay from $\lvert e_2\rangle$ to $\lvert s_2\rangle$ \cite{PRXQuantum.3.010201}.
After the charging process is completed, the stored energy remains in the long-lived metastable state $\lvert s_2\rangle$.
For simplicity, we assume $\omega_1 = \omega_2 \equiv \omega_0$ throughout this work.

Under the rotating-wave approximation and linearizing the dispersion around the frequency $\omega_0$, corresponding to wave vectors $\pm k_0$ \cite{PhysRevA.79.023837,PhysRevLett.95.213001,witthaut2010photon,PhysRevA.87.013820}, we work in the interaction picture with respect to 
$
H_0 =\omega_{s}\sigma_{ss}^{(2)}+ \omega_{0} \left[\sigma_{ee}^{(1)} +\sigma_{ee}^{(2)}+\sum_{\alpha=l,r}\int_{-\infty}^{+\infty} dk_{\alpha}   a_{k_{\alpha}}^{\dagger} a_{k_{\alpha}}\right]
$. To account for the additional decay of the excited state $\vert e_2\rangle$ into the Markovian 
reservoir  other than the waveguide modes, we phenomenologically introduce a non-Hermitian term $-i\frac{\Gamma_{es}}{2}\sigma_{ee}^{(2)}$ \cite{PhysRevLett.110.113601,RevModPhys.89.021001} into the Hamiltonian. We thus obtain
\begin{eqnarray}\label{eq1} 
H &&= \sum_{\alpha=l,r} \int_{-\infty}^{+\infty} dk_{\alpha}  \Delta_{k_{\alpha}}  a_{k_{\alpha}}^{\dagger} a_{k_{\alpha}}-i\frac{\Gamma_{es}}{2}\sigma_{ee}^{(2)}\nonumber \\&&+~\sum_{j=1}^2 \sum_{\alpha=l,r}[\int_{-\infty}^{+\infty} dk_{\alpha}  g_{ j,_{\alpha} }a_{k_{\alpha} } e^{ik_{\alpha} x_j}\sigma_{eg}^{(j)}  +\mathrm{H.c.}],
\end{eqnarray}
where $\Delta_{k_{\alpha}}=\omega_{k_{\alpha}}-\omega_0$ is the detuning.
The subscripts $l$ and $r$ are used to label the 
left- and right-propagating modes.
Here, $\omega_{k_{\alpha}}$ $(\alpha=l,r)$ denotes the frequency of the propagating photon mode with wave vector $k_{\alpha}$, and $a_{k_{\alpha}}^{\dagger}$ ($a_{k_{\alpha}}$) is the bosonic creation (annihilation) operator of the corresponding waveguide mode, satisfying the  commutation relation $[a_{k_{\alpha}}, a_{k_{\alpha}'}^{\dagger}] = \delta(k_{\alpha} - k_{\alpha}')$.   $\sigma_{AB}^{(j)}=|A_j\rangle\langle B_j|$ represent the atomic transition operators of the quantum charger and the QB.

The state of the total system in the single-excitation
subspace can be written as $\vert \psi(t)\rangle=\sum_{\alpha=l,r} \int_{-\infty}^{+\infty} dk_{\alpha}  c_{k_{\alpha}}(t)a^{\dagger}_{k_{\alpha}} \vert 0,g_1,g_2\rangle+c_{e1}(t) \vert 0,e_1,g_2\rangle+c_{e2}(t) \vert 0,g_1,e_2\rangle$, where $c_{k_{\alpha}}(t)$ denotes the field amplitude in $k$-space, and $c_{e1}(t)$ and $c_{e2}(t)$ represent the probability amplitudes of finding the excitation in the quantum charger and the QB, respectively.
By solving the time-dependent Schr\"{o}dinger equation $i(d/dt)\vert \psi(t)\rangle=H\vert \psi(t)\rangle$, and
after eliminating the waveguide modes, we obtain the delay differential equations {\cite{supplemental}}
\begin{equation}\label{eq2}
\begin{aligned}
&\dfrac{dc_{e1}(t)}{dt}=-\dfrac{\Gamma_{1}}{2}c_{e1}(t)-\Gamma_{12,l}e^{i\phi}c_{e2}(t-\tau)\Theta(t-\tau),\\
&\dfrac{dc_{e2}(t)}{dt}=-\dfrac{\Gamma_{2}+\Gamma_{es}}{2}c_{e2}(t)-\Gamma_{12,r}e^{i\phi}c_{e1}(t-\tau)\Theta(t-\tau),
\end{aligned}
\end{equation}
where $\Gamma_j =\sum_{\alpha=l,r} \Gamma_{j,\alpha} $, $\Gamma_{j,\alpha}=2\pi g_{j,\alpha}^2/v_g$,   $\Gamma_{12,\alpha}=\sqrt{\Gamma_{1,\alpha}\Gamma_{2,\alpha}}$,   $\phi=k_0(x_2-x_1)$, $\tau=(x_2-x_1)/v_g$, and $\Theta$ is the Heaviside step function. 
When $\Gamma_{j,r} = \Gamma_{j,l} = \Gamma_j/2$, the system corresponds to the RI case.  
When $\Gamma_{j,r} = \Gamma_j$ and $\Gamma_{j,l} = 0$, it corresponds to the NRI case, where chiral coupling gives rise to a nonreciprocal waveguide-mediated interaction between the charger and the QB. 
For large propagation delays, the influence of the propagation phase is strongly suppressed because successive photon-mediated interactions occur at widely separated time intervals, rendering the population dynamics largely insensitive to $\phi$ \cite{supplemental}. Therefore, in the following discussion, we set $\phi=0$.

With the time-domain response function defined as $\mathcal{G}(t)=
[\exp\!\left(-\frac{\Gamma_1}{2}t\right)
-
\exp\!\left(-\frac{\Gamma_2+\Gamma_{es}}{2}t\right)]/
(\frac{\Gamma_2+\Gamma_{es}}{2}-\frac{\Gamma_1}{2})$,
we further obtain from Eq. \eqref{eq2} the explicit solution for $c_{ej}(t)$ as \cite{supplemental}
\begin{equation}\label{eq3}
\begin{aligned}
&c_{e1}(t)
=e^{-\frac{\Gamma_1 t}{2}}+\{
e^{-\frac{\Gamma_1 t}{2}}\Gamma_{12,l}\Gamma_{12,r}
\sum_{n=0}^{\infty}
\left(\Gamma_{12,l}\Gamma_{12,r}\right)^n \\
&~~~~~~~~~~~\times e^{\Gamma_1 (n+1)\tau}\int_{0}^{t-(2n+2)\tau}e^{\frac{\Gamma_1 u}{2}}
\mathcal{G}^{\star(n+1)}(u)
du\}\\
&~~~~~~~~~~~\times\Theta(t-(2n+2)\tau),\\
&c_{e2}(t)=
-\Gamma_{12,r}
\sum_{n=0}^{\infty}
\left(\Gamma_{12,l}\Gamma_{12,r}\right)^n
\mathcal{G}^{\star(n+1)}\\
&~~~~~~~~~~~\times(t-(2n+1)\tau)
\Theta(t-(2n+1)\tau),
\end{aligned}
\end{equation}
where $\mathcal{G}^{\star(n+1)}(t)=\int_{0}^{t}\mathcal{G}(t-t')\mathcal{G}^{\star(n)}(t')dt'$ with $\mathcal{G}^{\star(0)}(t)=\delta(t)$. Here, $\star$ denotes the convolution operation.
In addition, the metastable state $\vert s_2\rangle$ is treated as an irreversible sink arising from its coupling to the Markovian reservoir with decay rate $\Gamma_{es}$. Its population is obtained from the probability flux out of the excited state $\vert e_2\rangle$, namely,
$dP_{s2}(t)/dt=\Gamma_{es} |c_{e2}(t)|^2$.  Accordingly, the state $\vert\psi(t)\rangle$ is not normalized, and its norm satisfies $\langle\psi(t)\vert\psi(t)\rangle=1-P_{s2}(t)$.

\begin{figure}[htbp]
	\centering
	\resizebox{1\columnwidth}{!}{
		\includegraphics{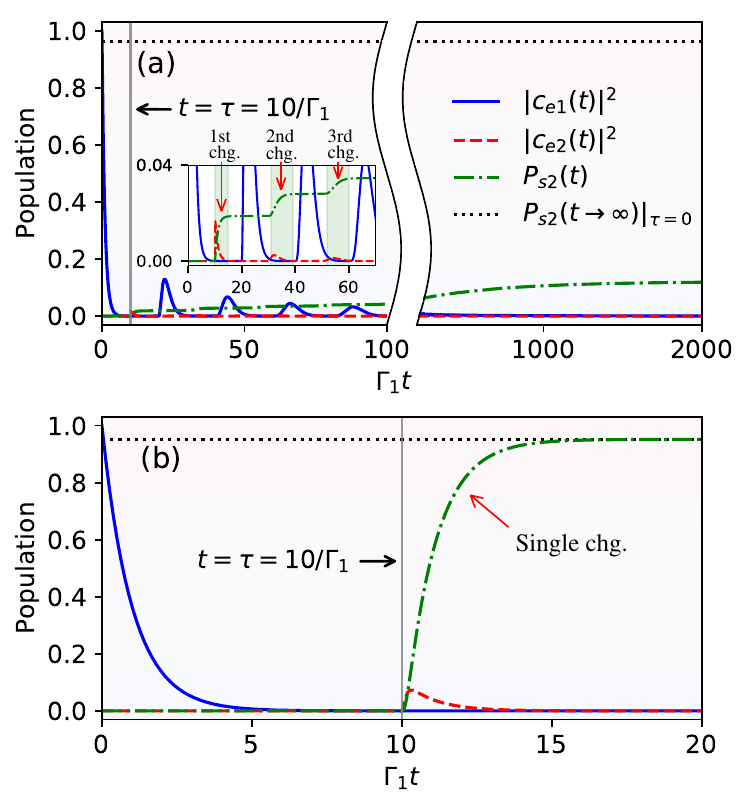}
	}
	\vspace{-15pt}
	\renewcommand\figurename{\textbf{FIG.}}
	\caption[2]{Time evolution of the populations of the charger, characterized by the probability amplitude $|c_{e1}(t)|^2$, and of the QB, characterized by the probability amplitudes $|c_{e2}(t)|^2$ and $P_{s2}(t)$. The black dotted line represents the steady-state population $P_{s2}(t\rightarrow\infty)$ for $\tau=0$. The gray vertical lines indicate the time delay $\tau=10/\Gamma_1$. Panel (a) corresponds to the RI case, with parameters $\Gamma_2=50\,\Gamma_1$ and $\Gamma_{es}=\Gamma_1$, whereas panel (b) corresponds to the NRI case, with $\Gamma_2=\Gamma_{es}=10\,\Gamma_1$. In panel (a), the three shaded regions in the inset correspond to the first, second, and third charging processes, respectively, whereas panel (b) illustrates a single charging process.}
	\label{fig.2}
\end{figure}

\textit{QB performance indicators and optimal charging conditions}—We now characterize the performance of the QB through three key thermodynamic quantities. Under the optimal coupling conditions, the first quantity is the energy stored in the QB \cite{supplemental}
\begin{equation}\label{eq4} 
\mathcal{E}(t)=\mathrm{Tr}[\rho_B(t)H_B]\approx\omega_s P_{s2}(t),
\end{equation}
where $H_B=\omega_{s}\sigma_{ss}^{(2)}+\omega_{0}\sigma_{ee}^{(2)}$ is the free Hamiltonian of the QB and $\rho_B(t)$ is its density matrix.
The second thermodynamic indicator is the QB's average charging power, given by $\mathcal{P}(t)=\mathcal{E}(t)/t$. The third key indicator is the maximum extractable energy, or ergotropy, defined as
\begin{equation}\label{eq5} 
\mathcal{W}(t)=\mathrm{Tr}[\rho_B(t)H_B]-\mathrm{Tr}[\tilde{\rho}_B(t)H_B],
\end{equation}
where $\tilde{\rho}_B(t)=\sum_n r_n(t)\vert \varepsilon_n\rangle\langle \varepsilon_n\vert$ denotes the passive state, with $r_1(t)\geq r_2(t)\geq r_3(t)$ being the eigenvalues of $\rho_B(t)$ and $\vert \varepsilon_n\rangle$ being the eigenstates of $H_B$ corresponding to the eigenvalues $\varepsilon_1=0$, $\varepsilon_2=\omega_s$, and $\varepsilon_3=\omega_0$, respectively \cite{PhysRevLett.125.180603,PhysRevE.102.042111}.

The decay rates $\Gamma_j$ and $\Gamma_{es}$ determine the charging efficiency. Therefore, selecting an appropriate combination of parameters is crucial for optimizing the charging performance.  In the case of $\tau = 0$, the steady-state population of the state $\lvert s_2\rangle$ is expressed as \cite{supplemental}
\begin{equation}\label{eq6}
P_{s2}(t\rightarrow\infty)|_{\tau=0}
=\\
\frac{4\Gamma_{es} \Gamma_{12,r}^2}
{\mathcal{D}},
\end{equation}
where $\mathcal{D}=\left(\Gamma_1+\Gamma_2+\Gamma_{es}\right)
\left[
\Gamma_1(\Gamma_2+\Gamma_{es})
-4\Gamma_{12,l}\Gamma_{12,r}
\right]$.
For the RI case, the steady-state population is given by 
$P_{s2}(t \rightarrow \infty)|_{\tau=0} = \Gamma_2 / (\Gamma_1 + \Gamma_2 + \Gamma_{es})$, 
which becomes significant in the parameter regime $\Gamma_2 \gg \Gamma_1 + \Gamma_{es}$. 
For instance, choosing $\Gamma_1 = \Gamma_{es} $ and $\Gamma_2 = 50\,\Gamma_1$ yields 
$P_{s2}(t \rightarrow \infty)|_{\tau=0} \approx 0.96$.
For the NRI case, the steady-state population takes the form 
$P_{s2}(t \rightarrow \infty)|_{\tau=0} = 4\Gamma_2\Gamma_{es} / [(\Gamma_2 + \Gamma_{es})(\Gamma_1 + \Gamma_2 + \Gamma_{es})]$, 
with the high-population region occurring in the regime $\Gamma_2 = \Gamma_{es} \gg \Gamma_1$. 
For example, setting  $\Gamma_2 = \Gamma_{es} = 10\,\Gamma_1$ gives 
$P_{s2}(t \rightarrow \infty)|_{\tau=0} \approx 0.95$. 
In principle, the charging efficiency in both cases can approach $100\%$ under more extreme parameter conditions. In the following, we investigate the time evolution of the system within the optimal charging parameter regime for $\tau \neq 0$ to explore the impact of increased charging distance on the steady-state charging efficiency.

\textit{Simulations of RI and NRI charging performance}—In Fig.~\ref{fig.2}, we plot the dynamical evolution of the system for $\tau=10/\Gamma_1$. As shown in Fig.~\ref{fig.2}(a) for the RI case, the dynamics of the metastable state $\vert s_2\rangle$ exhibits a step-like ascending behavior, while the energy undergoes delayed oscillations between the charger and the QB. By examining the explicit solutions given in Eq.~\eqref{eq3}, the above dynamical behaviors can be understood from an analytical perspective.
Specifically, the probability amplitude of the QB is given by
$c^{\mathrm{RI}}_{e2}(t)
=
-\frac{\sqrt{\Gamma_1\Gamma_2}}{2}
\sum_{n=0}^{\infty}
\left(\frac{\Gamma_1\Gamma_2}{4}\right)^n 
\mathcal{G}^{\star(n+1)}(t-(2n+1)\tau)
\Theta(t-(2n+1)\tau) 
$ \cite{supplemental},
which naturally accounts for the continuous oscillatory charging behavior.
In addition, when the time delay associated with the charging distance is taken into account, the RI case exhibits enhanced energy dissipation through the waveguide compared with the case of $\tau=0$, leading to a rapid reduction in the steady-state population. This behavior arises because the non-rechargeable energy transmission follows the cyclic process
$
\vert 0, e_1, g_2\rangle
\xrightarrow{\Gamma_1}
\vert 1, g_1, g_2\rangle
\xrightarrow{\Gamma_2}
\vert 0, g_1, e_2\rangle
\xrightarrow{\Gamma_2}
\vert 1, g_1, g_2\rangle
\xrightarrow{\Gamma_1}
\vert 0, e_1, g_2\rangle
$.
Such a closed loop causes energy to be repeatedly emitted into the waveguide.

\begin{figure}[htbp]
	\centering
	\resizebox{1\columnwidth}{!}{
		\includegraphics{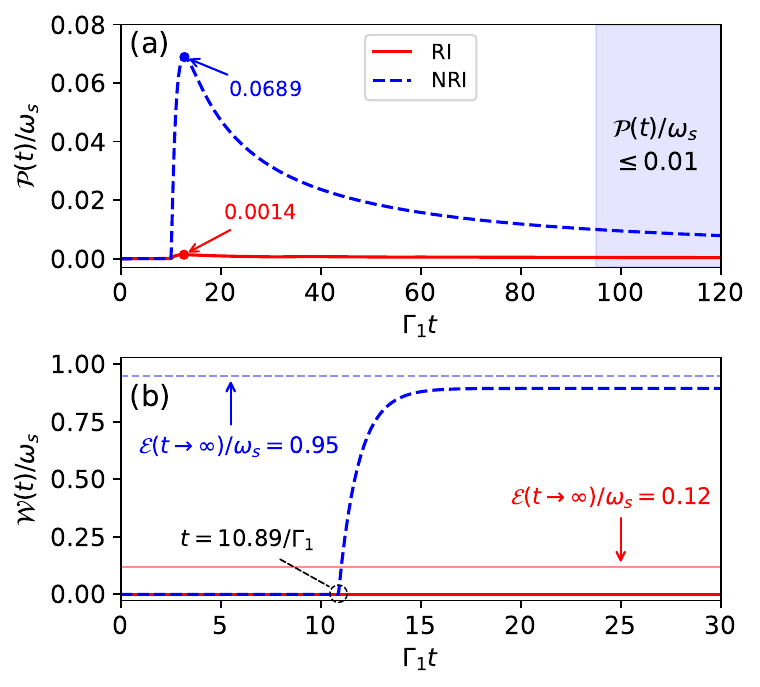}
	}
	\vspace{-15pt}
	\renewcommand\figurename{\textbf{FIG.}}
	\caption[3]{Time evolution of (a) the normalized average charging power $\mathcal{P}(t)/\omega_s$  and (b) the normalized ergotropy $\mathcal{W}(t)/\omega_s$. The red solid line represents the RI case with parameters $\Gamma_2=50\,\Gamma_1$ and $\Gamma_{es}=\Gamma_1$, while the blue dashed line represents the NRI case with $\Gamma_2=\Gamma_{es}=10\,\Gamma_1$. In panel (a), the blue and red dots represent the maximum charging powers for the NRI and RI cases, respectively, while the shaded region indicates $\mathcal{P}(t)/\omega_s\leq 0.01$. In panel (b), the semi-transparent blue line segments represent the normalized steady-state energy $\mathcal{E}(t\rightarrow\infty)/\omega_s$ in the NRI case, while the semi-transparent red line segments represent the corresponding quantity in the RI case. The other parameter is $\tau=10/\Gamma_1$.
	}
	\label{fig.3}
\end{figure}

As shown in Fig.~\ref{fig.2}(b) for the NRI case, the probability amplitude of the QB is given by
$ c^{\mathrm{NRI}}_{e2}(t)=-\sqrt{\Gamma_1\Gamma_2}\, \mathcal{G}\!\bigl(t-\tau\bigr)\, \Theta\!\bigl(t-\tau\bigr) $ \cite{supplemental}.
We find that $P_{s2}(t=20/\Gamma_1)|_{\tau=10/\Gamma_1}= P_{s2}(t\rightarrow\infty)|_{\tau=0}$, indicating that increasing the charging distance has no effect on the  steady-state population. In fact, it can be analytically demonstrated that \cite{supplemental}
\begin{eqnarray}\label{eq7}
	P_{s2}(t\rightarrow\infty)&&=\Gamma_{es} \int_0^\infty |c^{\mathrm{NRI}}_{e2}(t')|^2  dt'\nonumber \\&& =\Gamma_1 \Gamma_2 \Gamma_{es} \int_0^\infty |\mathcal{G}(u)|^2  du,
\end{eqnarray}
which is independent of $\tau$. The time delay only determines the onset of the charging process. Therefore, for a lossless waveguide, the steady-state charging efficiency is uniquely determined once all coupling parameters are specified. Furthermore, by comparing Fig.~\ref{fig.2}(a) and Fig.~\ref{fig.2}(b), we observe that the charging speed in the NRI case is significantly faster than that in the RI case when each system is operated under its respective optimal coupling regime.  For the case with identical coupling parameters, a detailed comparison and analysis are provided in the Supplemental Material \cite{supplemental}.

To facilitate experimental verification, we therefore investigate the dynamics of the field emitted from the  waveguide.
By performing the Fourier transform from momentum space to real space with $c_{x}(t)=\frac{1}{\sqrt{2\pi}}\sum_{\alpha=l,r}\int_{-\infty}^{+\infty}d{k_{\alpha}}
c_{k_{\alpha}}(t) e^{ik_{\alpha} x}$ \cite{PhysRevA.31.3761},  
and assuming a photon detector is placed on the right side of the QB at position $x_r=x_2+d$, we have 
$
c_{x_r}(t)=\frac{-i\sqrt{2\pi}}{v_g}  [g_{1,{r}}e^{ik_{0}(x_2-x_1+d)} c_{e1}(t-\tau-d/v_g) \Theta(t-\tau-d/v_g)+g_{2,{r}}e^{ik_{0}d}c_{e2}(t-d/v_g) \Theta(t-d/v_g) ].
$
If the photon detector is instead positioned on the left side of the charger at $x_l=x_1-d$, there is
$
c_{x_l}(t)=\frac{-i\sqrt{2\pi}}{v_g}  [g_{2,{l}}e^{ik_{0}(x_2-x_1+d)}c_{e2}(t-\tau-d/v_g) \Theta(t-\tau-d/v_g)\nonumber +g_{1,{l}}e^{ik_{0}d} c_{e1}(t-d/v_g) \Theta(t-d/v_g)]
$ \cite{supplemental}.

Fig.~\ref{fig.3} shows the characteristics of the QB during the charging process. For the NRI case  in Fig.~\ref{fig.3} (a), it can be observed that, after the delay period, the average charging power $\mathcal{P}(t)$ increases rapidly at first and then decreases gradually. Meanwhile, for the corresponding ergotropy in Fig.~\ref{fig.3} (b), after the delayed contact, an additional short period of evolution is required before it starts to increase and gradually approaches a stable value. Unlike the population transfer process, where the stored energy is directly reflected by the population of the metastable state $\vert s_2\rangle$, we find that $\mathcal{W}(t\rightarrow\infty)\neq\mathcal{E}(t\rightarrow\infty)$, indicating that a fraction of the energy stored in the QB is not extractable.
For the RI case in Fig.~\ref{fig.3} (a), the average charging power remains at a relatively low level after the delay period. This phenomenon can be understood from Fig.~\ref{fig.2}: due to the multiple oscillatory charging cycles, the energy increments in individual charging steps are significantly smaller in the RI case than in the NRI case, resulting in a much lower peak in the average charging power.

Notably, for the RI case in Fig.~\ref{fig.3}(b), $P_{s_2}(t)$ remains below 0.5 throughout the charging process, resulting in zero ergotropy according to Eq.~\eqref{eq5}. In the steady state, the QB remains passive, as $\mathcal{E}(t\rightarrow\infty)/\omega_s=P_{s_2}(t\rightarrow\infty)\simeq 0.12<0.5$. This demonstrates that the distinction between NRI and RI goes beyond their charging efficiencies. Rather, it highlights the importance of NRI for effective remote charging: in the NRI regime, the stored energy can be efficiently converted into extractable work, whereas in the RI regime, the QB may retain a finite amount of energy while remaining passive, with no extractable work available.

\begin{figure}[htbp]
	\centering
	\resizebox{1\columnwidth}{!}{
		\includegraphics{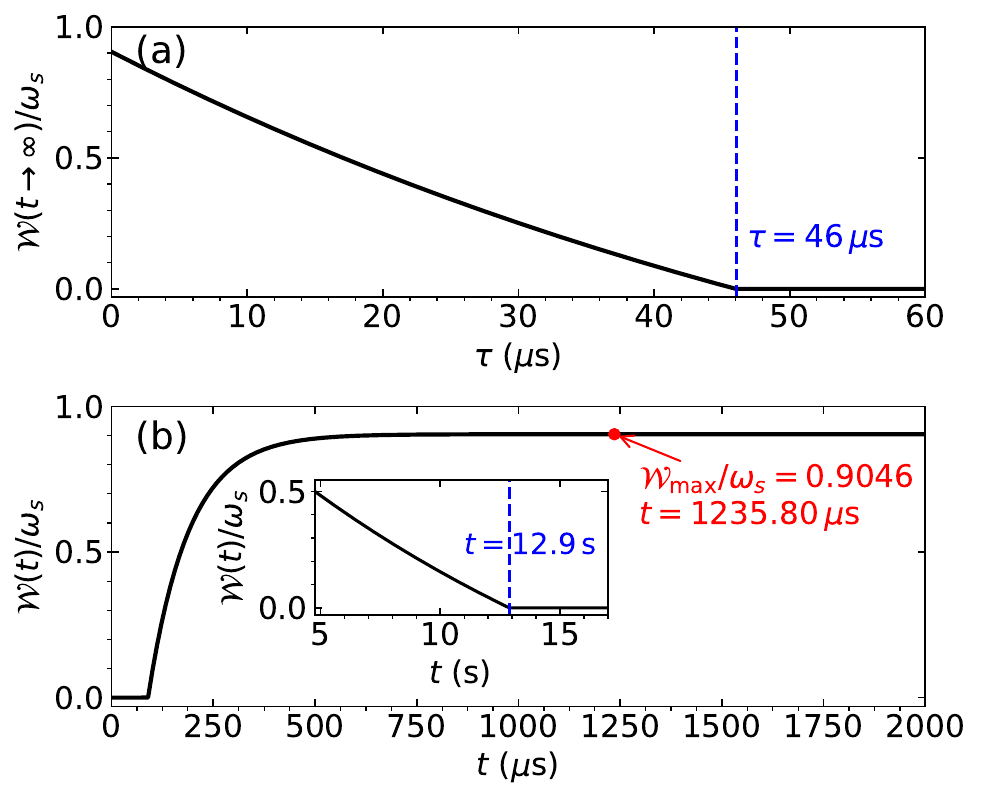}
	}
	\vspace{-15pt}
	\renewcommand\figurename{\textbf{FIG.}}
	\caption[4]{The steady-state normalized ergotropy $\mathcal{W}(t\rightarrow\infty)/\omega_s$ for the NRI case as a function of $\tau$, with waveguide loss included ($\gamma/2\pi=1.11\,\mathrm{kHz}$) and metastable-state decay neglected ($\kappa_s=0$), is shown in panel (a). Panel (b) shows the time evolution of the normalized ergotropy $\mathcal{W}(t)/\omega_s$ for the NRI case with $\tau=0$, accounting for metastable-state decay ($\kappa_s/2\pi=7.96\,\mathrm{mHz}$) while neglecting waveguide loss ($\gamma=0$). The other parameters are $\Gamma_2=\Gamma_{es}=10\,\Gamma_1$ and $\Gamma_1/2\pi=1.59\,\mathrm{kHz}$.
	}
	\label{fig.4}
\end{figure}

\textit{Robust  remote charging under realistic conditions}—Having discussed quantum charging in the lossless NRI case, we now consider a more realistic scenario that accounts for waveguide loss $\gamma$ and the finite lifetime of the metastable state $\vert s_2\rangle$, characterized by the decay rate $\kappa_s$. Experimentally, telecom-band optical fibers can exhibit attenuation coefficients as low as $\sim0.3\,\mathrm{dB/km}$ \cite{ITU2024}, corresponding to a field-amplitude attenuation rate of $\gamma/2\pi\simeq 1.11$\,kHz for a typical group velocity of $v_g\approx2\times10^8\,\mathrm{m/s}$. Accordingly, we phenomenologically account for waveguide dissipation by modifying the effective coupling coefficient in Eq.~(\ref{eq2}) as $\Gamma_{12,\alpha}\rightarrow e^{-\gamma\tau}\Gamma_{12,\alpha}$. As shown in Fig.~\ref{fig.4}(a), the steady state ergotropy $\mathcal{W}(t\rightarrow\infty)$ decreases monotonically with increasing propagation delay $\tau$ and vanishes at $\tau=46\,\mu\mathrm{s}$. In addition,
long-lived metastable states have been demonstrated in atomic systems. For example, the $\vert{}^3P_0\rangle$ state of $^{171}\mathrm{Yb}$ has a lifetime of approximately $20~\mathrm{s}$, corresponding to a decay rate of $\kappa_s/2\pi\simeq 7.96$\,mHz \cite{li2025parallelized}. To account for the finite lifetime of $\vert s_2\rangle$, we introduce the decay rate $\kappa_s$ through the rate equation $dP_{s2}(t)/dt=\Gamma_{es}|c_{e2}(t)|^2-\kappa_s P_{s2}(t)$. As shown in Fig.~\ref{fig.4}(b), the effect of $\kappa_s$ on the ergotropy $\mathcal{W}(t)$ is negligible during the initial charging stage, with the maximum ergotropy remaining almost unchanged compared with the case of $\kappa_s=0$. Moreover, the stored energy remains available for extraction over a timescale of approximately $12.9\,\mathrm{s}$. The above analysis indicates that our scheme is highly robust against the negative factors.

\textit{Conclusion}—In this work, we have investigated remote quantum charging in a waveguide-mediated system by comparing RI and NRI between the charger and the QB. By deriving analytical solutions of the delayed dynamics, we identify the optimal coupling conditions for achieving nearly $100\%$ population transfer to the metastable state in both regimes. In the absence of waveguide losses, the NRI maintains distance-independent charging efficiency, while the RI  exhibits energy oscillations under finite propagation delays and degraded charging performance. More importantly, we reveal that nonreciprocity is not merely beneficial for accelerating charging, but becomes essential for realizing effective energy storage with finite extractable work in the long-distance regime. 
Our results establish nonreciprocal waveguide-mediated interactions as a fundamental resource for overcoming the limitations arising from finite propagation delays in quantum energy transfer. The framework can be further extended to the ultrastrong-coupling regime \cite{niemczyk2010circuit,braumuller2017analog,yoshihara2017superconducting,frisk2019ultrastrong,RevModPhys.91.025005}, offering new opportunities for accelerating quantum charging dynamics.

\textit{Acknowledgments}—JCZ is supported by the National Natural Science Foundation of China (Grant No.~12604534) and the China Postdoctoral Science Foundation (Grant No.~2026M800830). XYL is supported
by the Innovation Program for Quantum Science and Technology (Grant No.
2024ZD0301000) and the National Science Fund for Distinguished Young
Scholars of China (Grant No. 12425502). YL is supported by the National Natural Science Foundation of China (Grant Nos. 
12574387 and 12547103) and the Innovation Program for Quantum Science and Technology (Grant No.~2023ZD0300704).

\bibliography{MainBibliography}

@misc{supplemental,
  title = {Supplemental Material},
  note = {See Supplemental Material for details}
}

@article{tq5r-9gnv,
  title = {Near-perfect superabsorption in a disordered {D}icke quantum battery},
  author = {Dong, Xing-Liang and Li, Peng-Bo and Xiao, Yun-Feng},
  journal = {Phys. Rev. A},
  volume = {113},
  issue = {4},
  pages = {043701},
  numpages = {10},
  year = {2026},
  month = {Apr},
  publisher = {American Physical Society},
  doi = {10.1103/tq5r-9gnv},
  url = {https://link.aps.org/doi/10.1103/tq5r-9gnv}
}

@article{4rp7-s37c,
  title = {Chiral quantum batteries},
  author = {Liu, Rong-Fang and Song, Wan-Lu and Yang, Wan-Li and Guan, Hua and An, Jun-Hong},
  journal = {Phys. Rev. Appl.},
  volume = {26},
  issue = {6},
  pages = {064010},
  numpages = {16},
  year = {2026},
  month = {Dec},
  publisher = {American Physical Society},
  doi = {10.1103/4rp7-s37c},
  url = {https://link.aps.org/doi/10.1103/4rp7-s37c}
}

@article{zg87-t4y5,
  title = {Charging Quantum Batteries with Chiral Squeezing},
  author = {Ahmadi, Borhan and Malavazi, Andr{\'e} H. A. and Splettstoesser, Janine and Horodecki, Pawe{\l{}} and Du, Lei},
  journal = {Phys. Rev. Lett.},
  volume = {137},
  issue = {18},
  pages = {180404},
  numpages = {9},
  year = {2026},
  month = {Oct},
  publisher = {American Physical Society},
  doi = {10.1103/zg87-t4y5},
  url = {https://link.aps.org/doi/10.1103/zg87-t4y5}
}

@article{PhysRevLett.125.180603,
  title = {Quantum Coherence and Ergotropy},
  author = {Francica, G. and Binder, F. C. and Guarnieri, G. and Mitchison, M. T. and Goold, J. and Plastina, F.},
  journal = {Phys. Rev. Lett.},
  volume = {125},
  issue = {18},
  pages = {180603},
  numpages = {8},
  year = {2020},
  month = {Oct},
  publisher = {American Physical Society},
  doi = {10.1103/PhysRevLett.125.180603},
  url = {https://link.aps.org/doi/10.1103/PhysRevLett.125.180603}
}

@article{PhysRevE.102.042111,
  title = {Ergotropy from coherences in an open quantum system},
  author = {{\ifmmode \mbox{\c{C}}\else \c{C}\fi{}}akmak, Bar{\ifmmode \imath \else \i \fi{}}{\ifmmode \mbox{\c{s}}\else \c{s}\fi{}}},
  journal = {Phys. Rev. E},
  volume = {102},
  issue = {4},
  pages = {042111},
  numpages = {11},
  year = {2020},
  month = {Oct},
  publisher = {American Physical Society},
  doi = {10.1103/PhysRevE.102.042111},
  url = {https://link.aps.org/doi/10.1103/PhysRevE.102.042111}
}

@article{PhysRevE.86.040106,
  title = {Quantum measurement and the first law of thermodynamics: The energy cost of measurement is the work value of the acquired information},
  author = {Jacobs, Kurt},
  journal = {Phys. Rev. E},
  volume = {86},
  issue = {4},
  pages = {040106(R)},
  numpages = {4},
  year = {2012},
  month = {Oct},
  publisher = {American Physical Society},
  doi = {10.1103/PhysRevE.86.040106},
  url = {https://link.aps.org/doi/10.1103/PhysRevE.86.040106}
}

@article{PhysRevLett.115.130501,
  title = {Energy Cost of Controlling Mesoscopic Quantum Systems},
  author = {Horowitz, Jordan M. and Jacobs, Kurt},
  journal = {Phys. Rev. Lett.},
  volume = {115},
  issue = {13},
  pages = {130501},
  numpages = {5},
  year = {2015},
  month = {Sep},
  publisher = {American Physical Society},
  doi = {10.1103/PhysRevLett.115.130501},
  url = {https://link.aps.org/doi/10.1103/PhysRevLett.115.130501}
}

@article{li2025parallelized,
  title={Parallelized telecom quantum networking with an ytterbium-171 atom array},
  author={Li, Lintao and Hu, Xiye and Jia, Zhubing and Huie, William and Sun, Won Kyu Calvin and Aakash and Dong, Yuhao and Hiri-O-Tuppa, Narisak and Covey, Jacob P},
  journal={Nat. Phys.},
  volume={21},
  number={11},
  pages={1826--1833},
  year={2025},
  publisher={Nature Publishing Group UK London},
  url = {https://www.nature.com/articles/s41567-025-03022-4}
}

@techreport{ITU2024,
  title={Recommendation ITU-T G.652: Characteristics of a Single-Mode Optical Fibre and Cable},
  author={{International Telecommunication Union}},
  institution={International Telecommunication Union},
  address={Geneva, Switzerland},
  year={2024},
  url={https://www.itu.int/rec/T-REC-G.652-202408-I}
}

@article{43n6-rnj3,
  title = {Giant-Atom Quantum Batteries: Lossless Energy Transfer via Interference Engineering},
  author = {Yan, Ke-Xiong and Liu, Yang and Xiao, Yang and Lin, Jun-Hao and Song, Jie and Chen, Ye-Hong and Nori, Franco and Xia, Yan},
  journal = {Phys. Rev. Lett.},
  volume = {136},
  issue = {18},
  pages = {180401},
  numpages = {7},
  year = {2026},
  month = {May},
  publisher = {American Physical Society},
  doi = {10.1103/43n6-rnj3},
  url = {https://link.aps.org/doi/10.1103/43n6-rnj3}
}

@article{niemczyk2010circuit,
  title={Circuit quantum electrodynamics in the ultrastrong-coupling regime},
  author={Niemczyk, Thomas and Deppe, F and Huebl, H and Menzel, EP and Hocke, F and Schwarz, MJ and Garcia-Ripoll, JJ and Zueco, D and H{\"u}mmer, T and Solano, E and others},
  journal={Nat. Phys.},
  volume={6},
  number={10},
  pages={772--776},
  year={2010},
  publisher={Nature Publishing Group UK London},
  url = {https://www.nature.com/articles/nphys1730}
}

@article{yoshihara2017superconducting,
  title={Superconducting qubit--oscillator circuit beyond the ultrastrong-coupling regime},
  author={Yoshihara, Fumiki and Fuse, Tomoko and Ashhab, Sahel and Kakuyanagi, Kosuke and Saito, Shiro and Semba, Kouichi},
  journal={Nat. Phys.},
  volume={13},
  number={1},
  pages={44--47},
  year={2017},
  publisher={Nature Publishing Group UK London},
  url = {https://www.nature.com/articles/nphys3906}
}

@article{braumuller2017analog,
  title={Analog quantum simulation of the Rabi model in the ultra-strong coupling regime},
  author={Braum{\"u}ller, Jochen and Marthaler, Michael and Schneider, Andre and Stehli, Alexander and Rotzinger, Hannes and Weides, Martin and Ustinov, Alexey V},
  journal={Nat. Commun.},
  volume={8},
  number={1},
  pages={779},
  year={2017},
  publisher={Nature Publishing Group UK London},
  url = {https://www.nature.com/articles/s41467-017-00894-w}
}

@article{frisk2019ultrastrong,
  title={Ultrastrong coupling between light and matter},
  author={Frisk Kockum, Anton and Miranowicz, Adam and De Liberato, Simone and Savasta, Salvatore and Nori, Franco},
  journal={Nat. Rev. Phys.},
  volume={1},
  number={1},
  pages={19--40},
  year={2019},
  publisher={Nature Publishing Group UK London},
  url = {https://www.nature.com/articles/s42254-018-0006-2}
}

@article{RevModPhys.91.025005,
  title = {Ultrastrong coupling regimes of light-matter interaction},
  author = {Forn-D\'{\i}az, P. and Lamata, L. and Rico, E. and Kono, J. and Solano, E.},
  journal = {Rev. Mod. Phys.},
  volume = {91},
  issue = {2},
  pages = {025005},
  numpages = {48},
  year = {2019},
  month = {Jun},
  publisher = {American Physical Society},
  doi = {10.1103/RevModPhys.91.025005},
  url = {https://link.aps.org/doi/10.1103/RevModPhys.91.025005}
}

@article{PhysRevLett.110.113601,
  title = {Persistent Quantum Beats and Long-Distance Entanglement from Waveguide-Mediated Interactions},
  author = {Zheng, Huaixiu and Baranger, Harold U.},
  journal = {Phys. Rev. Lett.},
  volume = {110},
  issue = {11},
  pages = {113601},
  numpages = {5},
  year = {2013},
  month = {Mar},
  publisher = {American Physical Society},
  doi = {10.1103/PhysRevLett.110.113601},
  url = {https://link.aps.org/doi/10.1103/PhysRevLett.110.113601}
}

@article{PhysRevA.87.013820,
  title = {Dynamics of spontaneous emission in a single-end photonic waveguide},
  author = {Tufarelli, Tommaso and Ciccarello, Francesco and Kim, M. S.},
  journal = {Phys. Rev. A},
  volume = {87},
  issue = {1},
  pages = {013820},
  numpages = {7},
  year = {2013},
  month = {Jan},
  publisher = {American Physical Society},
  doi = {10.1103/PhysRevA.87.013820},
  url = {https://link.aps.org/doi/10.1103/PhysRevA.87.013820}
}

@article{PhysRevResearch.6.023091,
  title = {Qutrit quantum battery: Comparing different charging protocols},
  author = {Gemme, Giulia and Grossi, Michele and Vallecorsa, Sofia and Sassetti, Maura and Ferraro, Dario},
  journal = {Phys. Rev. Res.},
  volume = {6},
  issue = {2},
  pages = {023091},
  numpages = {13},
  year = {2024},
  month = {Apr},
  publisher = {American Physical Society},
  doi = {10.1103/PhysRevResearch.6.023091},
  url = {https://link.aps.org/doi/10.1103/PhysRevResearch.6.023091}
}

@article{hu2022optimal,
  title={Optimal charging of a superconducting quantum battery},
  author={Hu, Chang-Kang and Qiu, Jiawei and Souza, Paulo JP and Yuan, Jiahao and Zhou, Yuxuan and Zhang, Libo and Chu, Ji and Pan, Xianchuang and Hu, Ling and Li, Jian and others},
  journal={Quantum Sci. Technol.},
  volume={7},
  number={4},
  pages={045018},
  year={2022},
  publisher={IOP Publishing},
  url = {https://iopscience.iop.org/article/10.1088/2058-9565/ac8444/meta}
}

@article{dou2022highly,
  title={Highly efficient charging and discharging of three-level quantum batteries through shortcuts to adiabaticity},
  author={Dou, Fu-Quan and Wang, Yuan-Jin and Sun, Jian-An},
  journal={Front. Phys.},
  volume={17},
  number={3},
  pages={31503},
  year={2022},
  publisher={Springer},
  url = {https://link.springer.com/article/10.1007/s11467-021-1130-5}
}

@article{PhysRevB.109.235432,
  title = {Three-level {D}icke quantum battery},
  author = {Yang, Dong-Lin and Yang, Fang-Mei and Dou, Fu-Quan},
  journal = {Phys. Rev. B},
  volume = {109},
  issue = {23},
  pages = {235432},
  numpages = {12},
  year = {2024},
  month = {Jun},
  publisher = {American Physical Society},
  doi = {10.1103/PhysRevB.109.235432},
  url = {https://link.aps.org/doi/10.1103/PhysRevB.109.235432}
}

@article{RevModPhys.89.021001,
  title = {Colloquium: Strongly interacting photons in one-dimensional continuum},
  author = {Roy, Dibyendu and Wilson, C. M. and Firstenberg, Ofer},
  journal = {Rev. Mod. Phys.},
  volume = {89},
  issue = {2},
  pages = {021001},
  numpages = {23},
  year = {2017},
  month = {May},
  publisher = {American Physical Society},
  doi = {10.1103/RevModPhys.89.021001},
  url = {https://link.aps.org/doi/10.1103/RevModPhys.89.021001}
}

@article{RevModPhys.95.045006,
  title = {Quantum repeaters: From quantum networks to the quantum internet},
  author = {Azuma, Koji and Economou, Sophia E. and Elkouss, David and Hilaire, Paul and Jiang, Liang and Lo, Hoi-Kwong and Tzitrin, Ilan},
  journal = {Rev. Mod. Phys.},
  volume = {95},
  issue = {4},
  pages = {045006},
  numpages = {66},
  year = {2023},
  month = {Dec},
  publisher = {American Physical Society},
  doi = {10.1103/RevModPhys.95.045006},
  url = {https://link.aps.org/doi/10.1103/RevModPhys.95.045006}
}

@article{cacciapuoti2019quantum,
  title={Quantum internet: Networking challenges in distributed quantum computing},
  author={Cacciapuoti, Angela Sara and Caleffi, Marcello and Tafuri, Francesco and Cataliotti, Francesco Saverio and Gherardini, Stefano and Bianchi, Giuseppe},
  journal={IEEE Netw.},
  volume={34},
  number={1},
  pages={137--143},
  year={2019},
  publisher={IEEE},
  url = {https://ieeexplore.ieee.org/abstract/document/8910635}
}

@article{kimble2008quantum,
  title={The quantum internet},
  author={Kimble, H Jeff},
  journal={Nature (London)},
  volume={453},
  number={7198},
  pages={1023--1030},
  year={2008},
  publisher={Nature Publishing Group},
  url = {https://www.nature.com/articles/nature07127}
}

@article{goold2016role,
  title={The role of quantum information in thermodynamics—a topical review},
  author={Goold, John and Huber, Marcus and Riera, Arnau and Rio, L{\'\i}dia del and Skrzypczyk, Paul},
  journal={J. Phys. A: Math. Theor.},
  volume={49},
  number={14},
  pages={143001},
  year={2016},
  publisher={IOP Publishing},
  url = {https://iopscience.iop.org/article/10.1088/1751-8113/49/14/143001/meta}
}

@article{PhysRevD.78.045006,
  title = {Quantum measurement information as a key to energy extraction from local vacuums},
  author = {Hotta, Masahiro},
  journal = {Phys. Rev. D},
  volume = {78},
  issue = {4},
  pages = {045006},
  numpages = {9},
  year = {2008},
  month = {Aug},
  publisher = {American Physical Society},
  doi = {10.1103/PhysRevD.78.045006},
  url = {https://link.aps.org/doi/10.1103/PhysRevD.78.045006}
}

@article{wehner2018quantum,
  title={Quantum internet: A vision for the road ahead},
  author={Wehner, Stephanie and Elkouss, David and Hanson, Ronald},
  journal={Science},
  volume={362},
  number={6412},
  pages={eaam9288},
  year={2018},
  publisher={American Association for the Advancement of Science},
  url = {https://www.science.org/doi/abs/10.1126/science.aam9288}
}

@article{ferraro2026opportunities,
  title={Opportunities and challenges of quantum batteries},
  author={Ferraro, Dario and Cavaliere, Fabio and Genoni, Marco G and Benenti, Giuliano and Sassetti, Maura},
  journal={Nat. Rev. Phys.},
  pages={1--13},
  year={2026},
  publisher={Nature Publishing Group},
 url = {https://www.nature.com/articles/s42254-025-00906-5}
}

@article{RevModPhys.89.015006,
  title = {Stimulated Raman adiabatic passage in physics, chemistry, and beyond},
  author = {Vitanov, Nikolay V. and Rangelov, Andon A. and Shore, Bruce W. and Bergmann, Klaas},
  journal = {Rev. Mod. Phys.},
  volume = {89},
  issue = {1},
  pages = {015006},
  numpages = {66},
  year = {2017},
  month = {Mar},
  publisher = {American Physical Society},
  doi = {10.1103/RevModPhys.89.015006},
  url = {https://link.aps.org/doi/10.1103/RevModPhys.89.015006}
}

@article{hymas2026superextensive,
  title={Superextensive electrical power from a quantum battery},
  author={Hymas, Kieran and Muir, Jack B and Tibben, Daniel and Van Embden, Joel and Hirai, Tadahiko and Dunn, Christopher J and G{\'o}mez, Daniel E and Hutchison, James A and Smith, Trevor A and Quach, James Q},
  journal={Light Sci. Appl.},
  volume={15},
  number={1},
  pages={168},
  year={2026},
  publisher={Nature Publishing Group UK London},
  url = {https://www.nature.com/articles/s41377-026-02240-6}
}

@article{PRXQuantum.3.010201,
  title = {Cooperative Quantum Phenomena in Light-Matter Platforms},
  author = {Reitz, Michael and Sommer, Christian and Genes, Claudiu},
  journal = {PRX Quantum},
  volume = {3},
  issue = {1},
  pages = {010201},
  numpages = {33},
  year = {2022},
  month = {Jan},
  publisher = {American Physical Society},
  doi = {10.1103/PRXQuantum.3.010201},
  url = {https://link.aps.org/doi/10.1103/PRXQuantum.3.010201}
}

@article{witthaut2010photon,
  title={Photon scattering by a three-level emitter in a one-dimensional waveguide},
  author={Witthaut, Dirk and S{\o}rensen, A S{\o}ndberg},
  journal={New J. Phys.},
  volume={12},
  number={4},
  pages={043052},
  year={2010},
  publisher={IOP Publishing},
 url = {https://iopscience.iop.org/article/10.1088/1367-2630/12/4/043052/meta}
}

@article{PhysRevB.99.205437,
  title = {Quantum versus classical many-body batteries},
  author = {Andolina, Gian Marcello and Keck, Maximilian and Mari, Andrea and Giovannetti, Vittorio and Polini, Marco},
  journal = {Phys. Rev. B},
  volume = {99},
  issue = {20},
  pages = {205437},
  numpages = {7},
  year = {2019},
  month = {May},
  publisher = {American Physical Society},
  doi = {10.1103/PhysRevB.99.205437},
  url = {https://link.aps.org/doi/10.1103/PhysRevB.99.205437}
}

@article{PhysRevE.99.052106,
  title = {Powerful harmonic charging in a quantum battery},
  author = {Zhang, Yu-Yu and Yang, Tian-Ran and Fu, Libin and Wang, Xiaoguang},
  journal = {Phys. Rev. E},
  volume = {99},
  issue = {5},
  pages = {052106},
  numpages = {6},
  year = {2019},
  month = {May},
  publisher = {American Physical Society},
  doi = {10.1103/PhysRevE.99.052106},
  url = {https://link.aps.org/doi/10.1103/PhysRevE.99.052106}
}

@article{PhysRevLett.120.117702,
  title = {High-Power Collective Charging of a Solid-State Quantum Battery},
  author = {Ferraro, Dario and Campisi, Michele and Andolina, Gian Marcello and Pellegrini, Vittorio and Polini, Marco},
  journal = {Phys. Rev. Lett.},
  volume = {120},
  issue = {11},
  pages = {117702},
  numpages = {6},
  year = {2018},
  month = {Mar},
  publisher = {American Physical Society},
  doi = {10.1103/PhysRevLett.120.117702},
  url = {https://link.aps.org/doi/10.1103/PhysRevLett.120.117702}
}

@article{PhysRevLett.116.093601,
  title = {Photonic Circuits with Time Delays and Quantum Feedback},
  author = {Pichler, Hannes and Zoller, Peter},
  journal = {Phys. Rev. Lett.},
  volume = {116},
  issue = {9},
  pages = {093601},
  numpages = {6},
  year = {2016},
  month = {Mar},
  publisher = {American Physical Society},
  doi = {10.1103/PhysRevLett.116.093601},
  url = {https://link.aps.org/doi/10.1103/PhysRevLett.116.093601}
}

@article{fn1b-2m9g,
  title = {Nonreciprocal open quantum battery network in a photonic waveguide array},
  author = {Guo, Yaowu and Cao, Lianzhen and Zhao, Jiaqiang},
  journal = {Phys. Rev. A},
  volume = {111},
  issue = {6},
  pages = {063520},
  numpages = {7},
  year = {2025},
  month = {Jun},
  publisher = {American Physical Society},
  doi = {10.1103/fn1b-2m9g},
  url = {https://link.aps.org/doi/10.1103/fn1b-2m9g}
}

@article{fbv7-m7sd,
  title = {Enhanced charging in multibattery systems by nonreciprocity},
  author = {Zhao, Hua-Wei and Xie, Yong and Huang, Xinyao and Zhang, Guo-Feng},
  journal = {Phys. Rev. A},
  volume = {112},
  issue = {2},
  pages = {022214},
  numpages = {14},
  year = {2025},
  month = {Aug},
  publisher = {American Physical Society},
  doi = {10.1103/fbv7-m7sd},
  url = {https://link.aps.org/doi/10.1103/fbv7-m7sd}
}

@article{PhysRevE.100.032107,
  title = {Stable adiabatic quantum batteries},
  author = {Santos, Alan C. and \ifmmode \mbox{\c{C}}\else \c{C}\fi{}akmak, B. and Campbell, Steve and Zinner, Nikolaj T.},
  journal = {Phys. Rev. E},
  volume = {100},
  issue = {3},
  pages = {032107},
  numpages = {8},
  year = {2019},
  month = {Sep},
  publisher = {American Physical Society},
  doi = {10.1103/PhysRevE.100.032107},
  url = {https://link.aps.org/doi/10.1103/PhysRevE.100.032107}
}

@article{PhysRevA.97.022106,
  title = {Spin-chain model of a many-body quantum battery},
  author = {Le, Thao P. and Levinsen, Jesper and Modi, Kavan and Parish, Meera M. and Pollock, Felix A.},
  journal = {Phys. Rev. A},
  volume = {97},
  issue = {2},
  pages = {022106},
  numpages = {9},
  year = {2018},
  month = {Feb},
  publisher = {American Physical Society},
  doi = {10.1103/PhysRevA.97.022106},
  url = {https://link.aps.org/doi/10.1103/PhysRevA.97.022106}
}

@article{PhysRevA.100.043833,
  title = {Aging of a quantum battery},
  author = {Pirmoradian, Faezeh and M\o{}lmer, Klaus},
  journal = {Phys. Rev. A},
  volume = {100},
  issue = {4},
  pages = {043833},
  numpages = {6},
  year = {2019},
  month = {Oct},
  publisher = {American Physical Society},
  doi = {10.1103/PhysRevA.100.043833},
  url = {https://link.aps.org/doi/10.1103/PhysRevA.100.043833}
}

@article{PhysRevB.98.205423,
  title = {Charger-mediated energy transfer in exactly solvable models for quantum batteries},
  author = {Andolina, Gian Marcello and Farina, Donato and Mari, Andrea and Pellegrini, Vittorio and Giovannetti, Vittorio and Polini, Marco},
  journal = {Phys. Rev. B},
  volume = {98},
  issue = {20},
  pages = {205423},
  numpages = {11},
  year = {2018},
  month = {Nov},
  publisher = {American Physical Society},
  doi = {10.1103/PhysRevB.98.205423},
  url = {https://link.aps.org/doi/10.1103/PhysRevB.98.205423}
}

@article{PhysRevLett.132.210402,
  title = {Nonreciprocal Quantum Batteries},
  author = {Ahmadi, B. and Mazurek, P. and Horodecki, P. and Barzanjeh, S.},
  journal = {Phys. Rev. Lett.},
  volume = {132},
  issue = {21},
  pages = {210402},
  numpages = {7},
  year = {2024},
  month = {May},
  publisher = {American Physical Society},
  doi = {10.1103/PhysRevLett.132.210402},
  url = {https://link.aps.org/doi/10.1103/PhysRevLett.132.210402}
}

@article{PhysRevA.79.023837,
  title = {Theory of single-photon transport in a single-mode waveguide. I. Coupling to a cavity containing a two-level atom},
  author = {Shen, Jung-Tsung and Fan, Shanhui},
  journal = {Phys. Rev. A},
  volume = {79},
  issue = {2},
  pages = {023837},
  numpages = {11},
  year = {2009},
  month = {Feb},
  publisher = {American Physical Society},
  doi = {10.1103/PhysRevA.79.023837},
  url = {https://link.aps.org/doi/10.1103/PhysRevA.79.023837}
}

@article{PhysRevLett.95.213001,
  title = {Coherent Single Photon Transport in a One-Dimensional Waveguide Coupled with Superconducting Quantum Bits},
  author = {Shen, Jung-Tsung and Fan, Shanhui},
  journal = {Phys. Rev. Lett.},
  volume = {95},
  issue = {21},
  pages = {213001},
  numpages = {4},
  year = {2005},
  month = {Nov},
  publisher = {American Physical Society},
  doi = {10.1103/PhysRevLett.95.213001},
  url = {https://link.aps.org/doi/10.1103/PhysRevLett.95.213001}
}

@article{RevModPhys.96.031001,
  title = {Colloquium: Quantum batteries},
  author = {Campaioli, Francesco and Gherardini, Stefano and Quach, James Q. and Polini, Marco and Andolina, Gian Marcello},
  journal = {Rev. Mod. Phys.},
  volume = {96},
  issue = {3},
  pages = {031001},
  numpages = {30},
  year = {2024},
  month = {Jul},
  publisher = {American Physical Society},
  doi = {10.1103/RevModPhys.96.031001},
  url = {https://link.aps.org/doi/10.1103/RevModPhys.96.031001}
}

@article{PhysRevE.87.042123,
  title = {Entanglement boost for extractable work from ensembles of quantum batteries},
  author = {Alicki, Robert and Fannes, Mark},
  journal = {Phys. Rev. E},
  volume = {87},
  issue = {4},
  pages = {042123},
  numpages = {4},
  year = {2013},
  month = {Apr},
  publisher = {American Physical Society},
  doi = {10.1103/PhysRevE.87.042123},
  url = {https://link.aps.org/doi/10.1103/PhysRevE.87.042123}
}

@article{PhysRevLett.118.150601,
  title = {Enhancing the Charging Power of Quantum Batteries},
  author = {Campaioli, Francesco and Pollock, Felix A. and Binder, Felix C. and C\'eleri, Lucas and Goold, John and Vinjanampathy, Sai and Modi, Kavan},
  journal = {Phys. Rev. Lett.},
  volume = {118},
  issue = {15},
  pages = {150601},
  numpages = {6},
  year = {2017},
  month = {Apr},
  publisher = {American Physical Society},
  doi = {10.1103/PhysRevLett.118.150601},
  url = {https://link.aps.org/doi/10.1103/PhysRevLett.118.150601}
}

@article{PhysRevLett.128.140501,
  title = {Quantum Charging Advantage Cannot Be Extensive without Global Operations},
  author = {Gyhm, Ju-Yeon and \ifmmode \check{S}\else \v{S}\fi{}afr\'anek, Dominik and Rosa, Dario},
  journal = {Phys. Rev. Lett.},
  volume = {128},
  issue = {14},
  pages = {140501},
  numpages = {6},
  year = {2022},
  month = {Apr},
  publisher = {American Physical Society},
  doi = {10.1103/PhysRevLett.128.140501},
  url = {https://link.aps.org/doi/10.1103/PhysRevLett.128.140501}
}

@article{binder2015quantacell,
  title={Quantacell: powerful charging of quantum batteries},
  author={Binder, Felix C and Vinjanampathy, Sai and Modi, Kavan and Goold, John},
  journal={New J. Phys.},
  volume={17},
  number={7},
  pages={075015},
  year={2015},
  publisher={IOP Publishing},
url = {https://iopscience.iop.org/article/10.1088/1367-2630/17/7/075015/meta}
}

@article{PhysRevB.99.035421,
  title = {Charger-mediated energy transfer for quantum batteries: An open-system approach},
  author = {Farina, Donato and Andolina, Gian Marcello and Mari, Andrea and Polini, Marco and Giovannetti, Vittorio},
  journal = {Phys. Rev. B},
  volume = {99},
  issue = {3},
  pages = {035421},
  numpages = {15},
  year = {2019},
  month = {Jan},
  publisher = {American Physical Society},
  doi = {10.1103/PhysRevB.99.035421},
  url = {https://link.aps.org/doi/10.1103/PhysRevB.99.035421}
}

@article{PhysRevLett.111.240401,
  title = {Entanglement Generation is Not Necessary for Optimal Work Extraction},
  author = {Hovhannisyan, Karen V. and Perarnau-Llobet, Mart\'{\i} and Huber, Marcus and Ac\'{\i}n, Antonio},
  journal = {Phys. Rev. Lett.},
  volume = {111},
  issue = {24},
  pages = {240401},
  numpages = {5},
  year = {2013},
  month = {Dec},
  publisher = {American Physical Society},
  doi = {10.1103/PhysRevLett.111.240401},
  url = {https://link.aps.org/doi/10.1103/PhysRevLett.111.240401}
}

@article{PhysRevLett.122.210601,
  title = {Dissipative Charging of a Quantum Battery},
  author = {Barra, Felipe},
  journal = {Phys. Rev. Lett.},
  volume = {122},
  issue = {21},
  pages = {210601},
  numpages = {6},
  year = {2019},
  month = {May},
  publisher = {American Physical Society},
  doi = {10.1103/PhysRevLett.122.210601},
  url = {https://link.aps.org/doi/10.1103/PhysRevLett.122.210601}
}

@article{PhysRevApplied.14.024092,
  title = {Using Dark States to Charge and Stabilize Open Quantum Batteries},
  author = {Quach, James Q. and Munro, William J.},
  journal = {Phys. Rev. Appl.},
  volume = {14},
  issue = {2},
  pages = {024092},
  numpages = {9},
  year = {2020},
  month = {Aug},
  publisher = {American Physical Society},
  doi = {10.1103/PhysRevApplied.14.024092},
  url = {https://link.aps.org/doi/10.1103/PhysRevApplied.14.024092}
}

@article{PhysRevLett.131.030402,
  title = {Battery Capacity of Energy-Storing Quantum Systems},
  author = {Yang, Xue and Yang, Yan-Han and Alimuddin, Mir and Salvia, Raffaele and Fei, Shao-Ming and Zhao, Li-Ming and Nimmrichter, Stefan and Luo, Ming-Xing},
  journal = {Phys. Rev. Lett.},
  volume = {131},
  issue = {3},
  pages = {030402},
  numpages = {7},
  year = {2023},
  month = {Jul},
  publisher = {American Physical Society},
  doi = {10.1103/PhysRevLett.131.030402},
  url = {https://link.aps.org/doi/10.1103/PhysRevLett.131.030402}
}

@article{bhattacharjee2021quantum,
  title={Quantum thermal machines and batteries},
  author={Bhattacharjee, Sourav and Dutta, Amit},
  journal={Eur. Phys. J. B},
  volume={94},
  number={12},
  pages={239},
  year={2021},
  publisher={Springer},
url = {https://link.springer.com/article/10.1140/epjb/s10051-021-00235-3}
}

@article{PhysRevLett.132.090401,
  title = {Remote Charging and Degradation Suppression for the Quantum Battery},
  author = {Song, Wan-Lu and Liu, Hai-Bin and Zhou, Bin and Yang, Wan-Li and An, Jun-Hong},
  journal = {Phys. Rev. Lett.},
  volume = {132},
  issue = {9},
  pages = {090401},
  numpages = {8},
  year = {2024},
  month = {Feb},
  publisher = {American Physical Society},
  doi = {10.1103/PhysRevLett.132.090401},
  url = {https://link.aps.org/doi/10.1103/PhysRevLett.132.090401}
}

@article{RevModPhys.91.025001,
  title = {Quantum resource theories},
  author = {Chitambar, Eric and Gour, Gilad},
  journal = {Rev. Mod. Phys.},
  volume = {91},
  issue = {2},
  pages = {025001},
  numpages = {48},
  year = {2019},
  month = {Apr},
  publisher = {American Physical Society},
  doi = {10.1103/RevModPhys.91.025001},
  url = {https://link.aps.org/doi/10.1103/RevModPhys.91.025001}
}

@article{PhysRevLett.122.047702,
  title = {Extractable Work, the Role of Correlations, and Asymptotic Freedom in Quantum Batteries},
  author = {Andolina, Gian Marcello and Keck, Maximilian and Mari, Andrea and Campisi, Michele and Giovannetti, Vittorio and Polini, Marco},
  journal = {Phys. Rev. Lett.},
  volume = {122},
  issue = {4},
  pages = {047702},
  numpages = {5},
  year = {2019},
  month = {Feb},
  publisher = {American Physical Society},
  doi = {10.1103/PhysRevLett.122.047702},
  url = {https://link.aps.org/doi/10.1103/PhysRevLett.122.047702}
}

@article{PhysRevResearch.5.013155,
  title = {Quantum advantage in charging cavity and spin batteries by repeated interactions},
  author = {Salvia, Raffaele and Perarnau-Llobet, Mart\'{\i} and Haack, G\'eraldine and Brunner, Nicolas and Nimmrichter, Stefan},
  journal = {Phys. Rev. Res.},
  volume = {5},
  issue = {1},
  pages = {013155},
  numpages = {13},
  year = {2023},
  month = {Feb},
  publisher = {American Physical Society},
  doi = {10.1103/PhysRevResearch.5.013155},
  url = {https://link.aps.org/doi/10.1103/PhysRevResearch.5.013155}
}

@article{rodriguez2024optimal,
  title={Optimal quantum control of charging quantum batteries},
  author={Rodriguez, RR and Ahmadi, Borhan and Su{\'a}rez, Gerardo and Mazurek, P and Barzanjeh, S and Horodecki, P},
  journal={New J. Phys.},
  volume={26},
  number={4},
  pages={043004},
  year={2024},
  publisher={IOP Publishing},
url = {https://iopscience.iop.org/article/10.1088/1367-2630/ad3843/meta}
}

@article{PhysRevA.107.032218,
  title = {Optimal control methods for quantum batteries},
  author = {Mazzoncini, Francesco and Cavina, Vasco and Andolina, Gian Marcello and Erdman, Paolo Andrea and Giovannetti, Vittorio},
  journal = {Phys. Rev. A},
  volume = {107},
  issue = {3},
  pages = {032218},
  numpages = {15},
  year = {2023},
  month = {Mar},
  publisher = {American Physical Society},
  doi = {10.1103/PhysRevA.107.032218},
  url = {https://link.aps.org/doi/10.1103/PhysRevA.107.032218}
}

@article{PhysRevA.107.042419,
  title = {Catalysis in charging quantum batteries},
  author = {Rodr\'{\i}guez, R. R. and Ahmadi, B. and Mazurek, P. and Barzanjeh, S. and Alicki, R. and Horodecki, P.},
  journal = {Phys. Rev. A},
  volume = {107},
  issue = {4},
  pages = {042419},
  numpages = {8},
  year = {2023},
  month = {Apr},
  publisher = {American Physical Society},
  doi = {10.1103/PhysRevA.107.042419},
  url = {https://link.aps.org/doi/10.1103/PhysRevA.107.042419}
}

@article{lodahl2017chiral,
  title={Chiral quantum optics},
  author={Lodahl, Peter and Mahmoodian, Sahand and Stobbe, S{\o}ren and Rauschenbeutel, Arno and Schneeweiss, Philipp and Volz, J{\"u}rgen and Pichler, Hannes and Zoller, Peter},
  journal={Nature (London)},
  volume={541},
  number={7638},
  pages={473--480},
  year={2017},
  publisher={Nature Publishing Group UK London},
url = {https://www.nature.com/articles/nature21037}
}

@article{PhysRevLett.121.153601,
  title = {Nonreciprocal Photon Blockade},
  author = {Huang, Ran and Miranowicz, Adam and Liao, Jie-Qiao and Nori, Franco and Jing, Hui},
  journal = {Phys. Rev. Lett.},
  volume = {121},
  issue = {15},
  pages = {153601},
  numpages = {8},
  year = {2018},
  month = {Oct},
  publisher = {American Physical Society},
  doi = {10.1103/PhysRevLett.121.153601},
  url = {https://link.aps.org/doi/10.1103/PhysRevLett.121.153601}
}

@article{PhysRevLett.120.023601,
  title = {Quantum-Limited Directional Amplifiers with Optomechanics},
  author = {Malz, Daniel and T\'oth, L\'aszl\'o D. and Bernier, Nathan R. and Feofanov, Alexey K. and Kippenberg, Tobias J. and Nunnenkamp, Andreas},
  journal = {Phys. Rev. Lett.},
  volume = {120},
  issue = {2},
  pages = {023601},
  numpages = {6},
  year = {2018},
  month = {Jan},
  publisher = {American Physical Society},
  doi = {10.1103/PhysRevLett.120.023601},
  url = {https://link.aps.org/doi/10.1103/PhysRevLett.120.023601}
}

@article{PhysRevA.109.063709,
  title = {Chiral and nonreciprocal transmission of single photons in coupled-resonator-waveguide systems},
  author = {Zheng, Jun-Cong and Dong, Xing-Liang and Chen, Jia-Qiang and Hei, Xin-Lei and Pan, Xue-Feng and Yao, Xiao-Yu and Ren, Yu-Meng and Qiao, Yi-Fan and Li, Peng-Bo},
  journal = {Phys. Rev. A},
  volume = {109},
  issue = {6},
  pages = {063709},
  numpages = {12},
  year = {2024},
  month = {Jun},
  publisher = {American Physical Society},
  doi = {10.1103/PhysRevA.109.063709},
  url = {https://link.aps.org/doi/10.1103/PhysRevA.109.063709}
}

@article{PhysRevA.111.043717,
  title = {Single-photon isolation and nonreciprocal frequency conversion in atom-waveguide systems},
  author = {Zheng, Jun-Cong and Zheng, Xiao-Wei and Hei, Xin-Lei and Qiao, Yi-Fan and Yao, Xiao-Yu and Pan, Xue-Feng and Ren, Yu-Meng and Huo, Xiao-Wen and Li, Peng-Bo},
  journal = {Phys. Rev. A},
  volume = {111},
  issue = {4},
  pages = {043717},
  numpages = {12},
  year = {2025},
  month = {Apr},
  publisher = {American Physical Society},
  doi = {10.1103/PhysRevA.111.043717},
  url = {https://link.aps.org/doi/10.1103/PhysRevA.111.043717}
}

@article{scheucher2016quantum,
  title={Quantum optical circulator controlled by a single chirally coupled atom},
  author={Scheucher, Michael and Hilico, Ad{\`e}le and Will, Elisa and Volz, J{\"u}rgen and Rauschenbeutel, Arno},
  journal={Science},
  volume={354},
  number={6319},
  pages={1577--1580},
  year={2016},
  publisher={American Association for the Advancement of Science},
url = {https://www.science.org/doi/abs/10.1126/science.aaj2118}
}

@article{hurst2018nonreciprocal,
  title={Nonreciprocal transmission and reflection of a chirally coupled quantum dot},
  author={Hurst, DL and Price, DM and Bentham, C and Makhonin, MN and Royall, B and Clarke, E and Kok, P and Wilson, LR and Skolnick, MS and Fox, AM},
  journal={Nano Lett.},
  volume={18},
  number={9},
  pages={5475--5481},
  year={2018},
  publisher={ACS Publications},
url = {https://pubs.acs.org/doi/abs/10.1021/acs.nanolett.8b01869}
}

@article{zhang2018thermal,
  title={Thermal-motion-induced non-reciprocal quantum optical system},
  author={Zhang, Shicheng and Hu, Yiqi and Lin, Gongwei and Niu, Yueping and Xia, Keyu and Gong, Jiangbin and Gong, Shangqing},
  journal={Nat. Photonics},
  volume={12},
  number={12},
  pages={744--748},
  year={2018},
  publisher={Nature Publishing Group UK London},
url = {https://www.nature.com/articles/s41566-018-0269-2}
}

@article{PhysRevLett.77.4728,
  title = {Quantum Reservoir Engineering with Laser Cooled Trapped Ions},
  author = {Poyatos, J. F. and Cirac, J. I. and Zoller, P.},
  journal = {Phys. Rev. Lett.},
  volume = {77},
  issue = {23},
  pages = {4728--4731},
  numpages = {0},
  year = {1996},
  month = {Dec},
  publisher = {American Physical Society},
  doi = {10.1103/PhysRevLett.77.4728},
  url = {https://link.aps.org/doi/10.1103/PhysRevLett.77.4728}
}

@article{PhysRevLett.112.133904,
  title = {Quantum-Limited Amplification via Reservoir Engineering},
  author = {Metelmann, A. and Clerk, A. A.},
  journal = {Phys. Rev. Lett.},
  volume = {112},
  issue = {13},
  pages = {133904},
  numpages = {5},
  year = {2014},
  month = {Apr},
  publisher = {American Physical Society},
  doi = {10.1103/PhysRevLett.112.133904},
  url = {https://link.aps.org/doi/10.1103/PhysRevLett.112.133904}
}

@article{PhysRevLett.134.180401,
  title = {Topological Quantum Batteries},
  author = {Lu, Zhi-Guang and Tian, Guoqing and L\"u, Xin-You and Shang, Cheng},
  journal = {Phys. Rev. Lett.},
  volume = {134},
  issue = {18},
  pages = {180401},
  numpages = {8},
  year = {2025},
  month = {May},
  publisher = {American Physical Society},
  doi = {10.1103/PhysRevLett.134.180401},
  url = {https://link.aps.org/doi/10.1103/PhysRevLett.134.180401}
}

@article{PhysRevA.31.3761,
  title = {Input and output in damped quantum systems: Quantum stochastic differential equations and the master equation},
  author = {Gardiner, C. W. and Collett, M. J.},
  journal = {Phys. Rev. A},
  volume = {31},
  issue = {6},
  pages = {3761--3774},
  numpages = {0},
  year = {1985},
  month = {Jun},
  publisher = {American Physical Society},
  doi = {10.1103/PhysRevA.31.3761},
  url = {https://link.aps.org/doi/10.1103/PhysRevA.31.3761}
}

@article{PhysRevX.5.021025,
  title = {Nonreciprocal Photon Transmission and Amplification via Reservoir Engineering},
  author = {Metelmann, A. and Clerk, A. A.},
  journal = {Phys. Rev. X},
  volume = {5},
  issue = {2},
  pages = {021025},
  numpages = {16},
  year = {2015},
  month = {Jun},
  publisher = {American Physical Society},
  doi = {10.1103/PhysRevX.5.021025},
  url = {https://link.aps.org/doi/10.1103/PhysRevX.5.021025}
}

@article{PhysRevA.41.2295,
  title = {Quantum {Z}eno effect},
  author = {Itano, Wayne M. and Heinzen, D. J. and Bollinger, J. J. and Wineland, D. J.},
  journal = {Phys. Rev. A},
  volume = {41},
  issue = {5},
  pages = {2295--2300},
  numpages = {0},
  year = {1990},
  month = {Mar},
  publisher = {American Physical Society},
  doi = {10.1103/PhysRevA.41.2295},
  url = {https://link.aps.org/doi/10.1103/PhysRevA.41.2295}
}

@article{PhysRevLett.89.080401,
  title = {Quantum {Z}eno Subspaces},
  author = {Facchi, P. and Pascazio, S.},
  journal = {Phys. Rev. Lett.},
  volume = {89},
  issue = {8},
  pages = {080401},
  numpages = {4},
  year = {2002},
  month = {Aug},
  publisher = {American Physical Society},
  doi = {10.1103/PhysRevLett.89.080401},
  url = {https://link.aps.org/doi/10.1103/PhysRevLett.89.080401}
}

@article{fwdy-lccn,
  title = {Non-{M}arkovian nonreciprocal interactions in waveguide-based systems},
  author = {Zheng, Jun-Cong and Cai, Guoqing and Li, Peng-Bo and Li, Yong},
  journal = {Phys. Rev. A},
  volume = {113},
  issue = {2},
  pages = {023703},
  numpages = {12},
  year = {2026},
  month = {Feb},
  publisher = {American Physical Society},
  doi = {10.1103/fwdy-lccn},
  url = {https://link.aps.org/doi/10.1103/fwdy-lccn}
}

\end{document}

\title{Supplemental Material for ``Nonreciprocity-Enabled Dynamical Remote Charging of Quantum Batteries''}

\date{\today}

\author{Jun-Cong Zheng}
\email{These authors contributed equally to this work.}
\affiliation{Center for Theoretical Physics, School of Physics and Optoelectronic Engineering, Hainan University, Haikou 570228, China}

\author{Zhi-Guang Lu}
\email{These authors contributed equally to this work.}
\affiliation{School of Physics and Institute for Quantum Science and Engineering, Huazhong University of Science and Technology and Wuhan institute of quantum technology, Wuhan, 430074, China}

\author{Xin-You L{\"u}}
\email{xinyoulu@hust.edu.cn}
\affiliation{School of Physics and Institute for Quantum Science and Engineering, Huazhong University of Science and Technology and Wuhan institute of quantum technology, Wuhan, 430074, China}

\author{Yong Li}
\email{yongli@hainanu.edu.cn}
\affiliation{Center for Theoretical Physics, School of Physics and Optoelectronic Engineering, Hainan University, Haikou 570228, China}

\begin{abstract}
	In this Supplemental Material, we provide detailed derivations and extended analyses supporting the main results presented in the main text. We first derive the delay-differential equations governing the system dynamics by systematically eliminating the waveguide degrees of freedom in the continuum limit. We then investigate the influence of the propagation phase on the system dynamics and obtain exact analytical expressions for $c_{ej}(t)$ and the corresponding population $P_{s2}(t)$, which fully capture the non-Markovian features induced by the time-delayed feedback. Subsequently, we identify the optimal coupling regime that maximizes the steady-state population of the $\vert s_2 \rangle$ level in the Markovian limit and elucidate the underlying physical mechanism in terms of interference and dissipation. We further compare the charging dynamics in the RI and NRI cases and systematically analyze the influence of a finite time delay $\tau$ on the steady-state population of the $\vert s_2 \rangle$ level for both configurations.
	We also examine the effect of waveguide loss and derive an analytical expression for the output field, establishing a direct connection between the system dynamics and experimentally accessible observables. We then derive general analytical expressions for three QB performance indicators, namely, the stored energy $\mathcal{E}(t)$, charging power $\mathcal{P}(t)$, and ergotropy $\mathcal{W}(t)$. Finally, we discuss the role of nonreciprocal interactions in quantum charging in a nonchiral waveguide system.
\end{abstract}

\maketitle

\onecolumngrid

\setcounter{equation}{0}
\renewcommand{\theequation}{S\arabic{equation}}

\setcounter{figure}{0}
\renewcommand{\thefigure}{S\arabic{figure}}

\setcounter{section}{0}
\renewcommand{\thesection}{\Roman{section}}
\section{I. DERIVATION OF THE DELAY DIFFERENTIAL EQUATION (2)}

Here, we derive the exact delay-differential equation governing the time evolution of the probability amplitudes in the charger-QB system. The system Hamiltonian in the interaction picture is expressed as

\begin{eqnarray}\label{eqs1} 
H &=& \sum_{\alpha=l,r} \int_{-\infty}^{+\infty} dk_{\alpha}  \Delta_{k_{\alpha}}  a_{k_{\alpha}}^{\dagger} a_{k_{\alpha}}-i\frac{\Gamma_{es}}{2}\sigma_{ee}^{(2)}+\sum_{j=1}^2 \sum_{\alpha=l,r}[\int_{-\infty}^{+\infty} dk_{\alpha}  g_{ j,_{\alpha} }a_{k_{\alpha} } e^{ik_{\alpha} x_j}\sigma_{eg}^{(j)}  +\mathrm{H.c.}].
\end{eqnarray}
The state of the total system in the single-excitation
subspace can be written as 

\begin{equation}\label{eqs2}
\vert \psi(t)\rangle=\sum_{\alpha=l,r} \int_{-\infty}^{+\infty} dk_{\alpha}  c_{k_{\alpha}}(t)a^{\dagger}_{k_{\alpha}} \vert 0,g_1,g_2\rangle+c_{e1}(t) \vert 0,e_1,g_2\rangle+c_{e2}(t) \vert 0,g_1,e_2\rangle,
\end{equation}
by solving the time-dependent Schr\"{o}dinger equation $i\dfrac{d\vert \psi(t)\rangle}{dt}=H\vert \psi(t)\rangle$, one obtains

\begin{equation}\label{eqs3}
\begin{aligned}
&\frac{dc_{k_l}(t)}{dt}=-i\Delta_{k_l} c_{k_l}(t)-ig_{1,l}e^{-ik_lx_1}c_{e1}(t)-ig_{2,l}e^{-ik_lx_2}c_{e2}(t) ,\\
&\frac{dc_{k_r}(t)}{dt}=-i\Delta_{k_r} c_{k_r}(t)-ig_{1,r}e^{-ik_rx_1}c_{e1}(t)-ig_{2,r}e^{-ik_rx_2}c_{e2}(t) ,\\
&\frac{dc_{e1}(t)}{dt}=-i\sum_{\alpha=l,r}\int_{-\infty}^{+\infty}  dk_{\alpha}  g_{1,\alpha}  c_{k_{\alpha}}(t)   e^{ik_{\alpha}x_1},\\
&\dfrac{dc_{e2}(t)}{dt}=-\dfrac{\Gamma_{es}}{2}c_{e2}(t)-i\sum_{\alpha=l,r}\int_{-\infty}^{+\infty}  dk_{\alpha}  g_{2,\alpha}  c_{k_{\alpha}}(t)   e^{ik_{\alpha}x_2}.
\end{aligned}
\end{equation}
In this work, we consider only the case where the two-level charger is initially prepared in the excited state, while the waveguide field is initialized in the vacuum state. Under these conditions,  the formal solutions for $c_{k_{\alpha}}(t)$  read

\begin{equation}\label{eqs4}
\begin{aligned}
&c_{k_{\alpha}}(t)=-i\int_0^{t} dt'[g_{1,{\alpha}}e^{-ik_{\alpha}x_1} c_{e1}(t')+g_{2,{\alpha}}e^{-ik_{\alpha}x_2}c_{e2}(t')] e^{-i\Delta_{k_{{\alpha}}} (t-t')}.
\end{aligned}
\end{equation}
By substituting Eq. (\ref{eqs4}) into the dynamical equation for $c_{k_{{\alpha}}}(t)$  in Eq. (\ref{eqs3}) and assuming $\int_{-\infty}^{+\infty} dk_{\alpha} = \int_{0}^{+\infty} d\omega_{k_{\alpha}} / v_g$, where $v_g $ is the photon group velocity, we obtain

\begin{eqnarray}\label{eqs5}
	\dfrac{dc_{e1}(t)}{dt} &&=
	-\int_0^t dt'\int_{0}^{+\infty}  [g_{1,r}^2 e^{-i\Delta_{k_r}(t-t')}c_{e1}(t')+g_{1,r}g_{2,r}e^{ik_r(x_1-x_2)}e^{-i\Delta_{k_r}(t-t')}c_{e2}(t')]\frac{d\omega_{k_r}}{v_g}\nonumber \\&&
	~~~-\int_0^t dt'\int_{0}^{+\infty}  [g_{1,l}^2 e^{-i\Delta_{k_l}(t-t')}c_{e1}(t')+g_{1,l}g_{2,l}e^{ik_l(x_1-x_2)}e^{-i\Delta_{k_l}(t-t')}c_{e2}(t')]\frac{d\omega_{k_l}}{v_g}\nonumber \\&&
	~~~\mathrm{substituting~the~linearized~waveguide~dispersion~relation}~ \Delta_{k_r} \simeq  (k_r-k_0) v_g~\mathrm{and}~ \Delta_{k_l} \simeq  - (k_l+k_0) v_g\nonumber \\&&
	=-\int_0^t dt'\int_{0}^{+\infty}  [g_{1,r}^2 e^{-i\Delta_{k_r}(t-t')}c_{e1}(t')+g_{1,r}g_{2,r}e^{ik_0(x_1-x_2)}e^{-i\Delta_{k_r}(t-t'+\frac{x_2-x_1}{v_g})}c_{e2}(t')]\frac{d\omega_{k_r}}{v_g}\nonumber \\&&
	~~~-\int_0^t dt'\int_{0}^{+\infty}  [g_{1,l}^2 e^{-i\Delta_{k_l}(t-t')}c_{e1}(t')+g_{1,l}g_{2,l}e^{ik_0(x_2-x_1)}e^{-i\Delta_{k_l}(t-t'-\frac{x_2-x_1}{v_g})}c_{e2}(t')]\frac{d\omega_{k_l}}{v_g}\nonumber \\&&
	=-\dfrac{2\pi}{v_g}\int_0^t dt'\{ (g_{1,r}^2+g_{1,l}^2)\delta(t-t')c_{e1}(t')+[g_{1,r}g_{2,r}e^{-i\phi}\delta(t-t'+\tau)+g_{1,l}g_{2,l}e^{i\phi}\delta(t-t'-\tau)] c_{e2}(t')\}
	\nonumber \\&&	
	=-\dfrac{\Gamma_{1,r}+\Gamma_{1,l}}{2}c_{e1}(t)-\Gamma_{12,l}e^{i\phi}c_{e2}(t-\tau)\Theta(t-\tau),
\end{eqnarray}
and
\begin{eqnarray}\label{eqs6}
	\dfrac{dc_{e2}(t)}{dt} &&=
	-\dfrac{\Gamma_{es}}{2}c_{e2}(t)-\int_0^t dt'\int_{0}^{+\infty}  [g_{2,r}^2 e^{-i\Delta_{k_r}(t-t')}c_{e2}(t')+g_{1,r}g_{2,r}e^{ik_r(x_2-x_1)}e^{-i\Delta_{k_r}(t-t')}c_{e1}(t')]\frac{d\omega_{k_r}}{v_g}\nonumber \\&&
	~~~-\int_0^t dt'\int_{0}^{+\infty}  [g_{2,l}^2 e^{-i\Delta_{k_l}(t-t')}c_{e2}(t')+g_{1,l}g_{2,l}e^{ik_l(x_2-x_1)}e^{-i\Delta_{k_l}(t-t')}c_{e1}(t')]\frac{d\omega_{k_l}}{v_g}\nonumber \\&&
	=-\dfrac{\Gamma_{es}}{2}c_{e2}(t)-\int_0^t dt'\int_{0}^{+\infty}  [g_{2,r}^2 e^{-i\Delta_{k_r}(t-t')}c_{e2}(t')+g_{1,r}g_{2,r}e^{ik_0(x_2-x_1)}e^{-i\Delta_{k_r}(t-t'-\frac{x_2-x_1}{v_g})}c_{e1}(t')]\frac{d\omega_{k_r}}{v_g}\nonumber \\&&
	~~~-\int_0^t dt'\int_{0}^{+\infty}  [g_{2,l}^2 e^{-i\Delta_{k_l}(t-t')}c_{e2}(t')+g_{1,l}g_{2,l}e^{ik_0(x_1-x_2)}e^{-i\Delta_{k_l}(t-t'+\frac{x_2-x_1}{v_g})}c_{e1}(t')]\frac{d\omega_{k_l}}{v_g}\nonumber \\&&
	=-\dfrac{\Gamma_{es}}{2}c_{e2}(t)-\dfrac{2\pi}{v_g}\int_0^t dt'\{ (g_{2,r}^2+g_{2,l}^2)\delta(t-t')c_{e2}(t')+[g_{1,r}g_{2,r}e^{i\phi}\delta(t-t'-\tau)+g_{1,l}g_{2,l}e^{-i\phi}\delta(t-t'+\tau)] c_{e1}(t')\}
	\nonumber \\&&	
	=-\dfrac{\Gamma_{es}+\Gamma_{2,r}+\Gamma_{2,l}}{2}c_{e2}(t)-\Gamma_{12,r}e^{i\phi}c_{e1}(t-\tau)\Theta(t-\tau),
\end{eqnarray}
where $\Gamma_{j,\alpha}=2\pi g_{j,\alpha}^2/v_g$,   $\Gamma_{12,\alpha}=\sqrt{\Gamma_{1,\alpha}\Gamma_{2,\alpha}}$,   $\phi=k_0(x_2-x_1)$, $\tau=(x_2-x_1)/v_g$. 

Finally, we obtain the delay differential equations as

\begin{equation}\label{eqs7}
\begin{aligned}
&\dfrac{dc_{e1}(t)}{dt}=-\dfrac{\Gamma_{1}}{2}c_{e1}(t)-\Gamma_{12,l}e^{i\phi}c_{e2}(t-\tau)\Theta(t-\tau),\\
&\dfrac{dc_{e2}(t)}{dt}=-\dfrac{\Gamma_{2}+\Gamma_{es}}{2}c_{e2}(t)-\Gamma_{12,r}e^{i\phi}c_{e1}(t-\tau)\Theta(t-\tau),
\end{aligned}
\end{equation}
where $\Gamma_j = \sum_{\alpha=l,r} \Gamma_{j,\alpha}$.
When $\Gamma_{j,r} = \Gamma_{j,l} = \Gamma_j/2$, the charger and the QB are symmetrically coupled to the left- and right-propagating modes of the waveguide.
In contrast, when $\Gamma_{j,r} = \Gamma_j$ and $\Gamma_{j,l} = 0$, the coupling becomes fully chiral, giving rise to a nonreciprocal waveguide-mediated interaction between the charger and the QB.
Notably, while the total dissipation rates of the charger and the QB into the waveguide remain unchanged, the waveguide-mediated interaction strength in the fully chiral case is twice that in the symmetric coupling case, thereby accelerating the charging process and enhancing the charging efficiency.

\begin{figure}[htbp]
	\centering
	\resizebox{0.6\columnwidth}{!}{
		\includegraphics{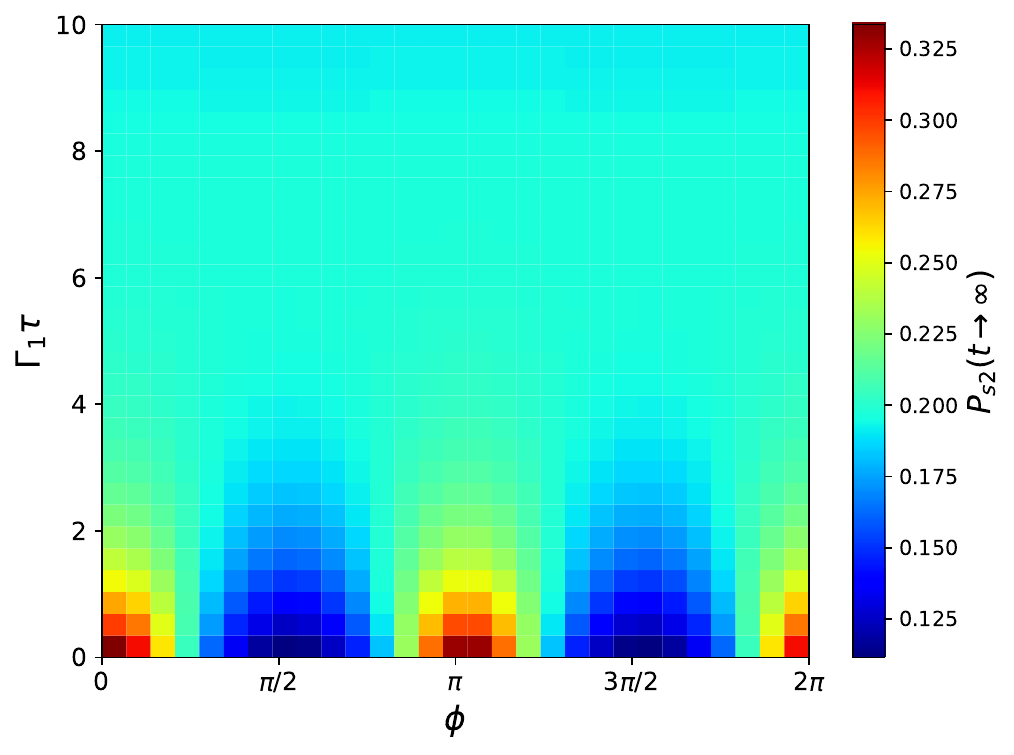}
	}
	\vspace{-10pt}
	\renewcommand\figurename{\textbf{FIG.}}
	\caption[S1]{The steady state population $P_{s2}(t \rightarrow \infty)$ for the RI case as a function of $\Gamma_1\tau$ and $\phi$, with the other parameters set to $\Gamma_2=\Gamma_{es}=\Gamma_1$.
	}
	\label{fig.S1}
\end{figure}

\section{II.  The Influence of the Propagation Phase  on the System Dynamics } 	
In this section, we analyze the influence of the propagation phase $\phi$ on the system dynamics for the RI case. As shown in Fig. \ref{fig.S1}, when the time delay is small, i.e., $\Gamma_1\tau<5$, the population $P_{s2}(t \rightarrow \infty)$ is strongly dependent on the propagation phase $\phi$. In contrast, when the time delay is large, i.e., $\Gamma_1\tau>5$, the population $P_{s2}(t \rightarrow \infty)$ becomes nearly insensitive to $\phi$. This behavior can be understood from the interplay between the propagation delay and spontaneous emission. The propagation phase affects the dynamics because the waveguide field emitted by one atom can coherently interfere with the spontaneous emission field of the other atom. When $\Gamma_1\tau\ll1$, the propagation time is shorter than the characteristic spontaneous-emission timescale $1/\Gamma_1$, allowing the propagated field to overlap coherently with the spontaneous emission of the other atom. The propagation phase $\phi$ therefore determines whether the interference is constructive or destructive, thereby modifying the effective spontaneous emission rate. In contrast, when $\Gamma_1\tau\gg1$, the atoms undergo most of their spontaneous emission before the propagation field arrives. As a result, the propagated field has only a weak coherent overlap with the spontaneous emission of the other atom, and the phase-dependent feedback is strongly suppressed. Consequently, the population $P_{s2}(t \rightarrow \infty)$ becomes nearly insensitive to the propagation phase $\phi$.

To analytically clarify why the propagation phase $\phi$ has a negligible
influence on the system dynamics in the large-delay regime, 
we introduce
$\gamma_1=\frac{\Gamma_1}{2},
\gamma_2=\frac{\Gamma_2+\Gamma_{es}}{2}
$ in Eq. \eqref{eqs7},
and consider the initial condition
$
c_{e1}(0)=1,
c_{e2}(0)=0.
$
For $0<t<\tau$, the delayed terms vanish because
$\Theta(t-\tau)=0$. The equations therefore reduce to
\begin{equation}\label{eqs8}
\frac{dc_{e1}(t)}{dt}
=-\gamma_1c_{e1}(t),
\qquad
\frac{dc_{e2}(t)}{dt}
=-\gamma_2c_{e2}(t),
\end{equation}
which gives
\begin{equation}\label{eqs9}
c_{e1}(t)=e^{-\gamma_1t},
\qquad
c_{e2}(t)=0.
\end{equation}
Thus, the dynamics in the first time interval is completely independent of the propagation phase $\phi$.

For the second time interval, $\tau<t<2\tau$, one has
$0<t-\tau<\tau$, and hence
$c_{e2}(t-\tau)=0$. Therefore,
\begin{equation}\label{eqs10}
\frac{dc_{e1}(t)}{dt}
=-\gamma_1c_{e1}(t),
\end{equation}
which gives
\begin{equation}\label{eqs11}
c_{e1}(t)=e^{-\gamma_1t}.
\end{equation}
The equation for $c_{e2}(t)$ becomes
\begin{equation}\label{eqs12}
\frac{dc_{e2}(t)}{dt}
=
-\gamma_2c_{e2}(t)
-\Gamma_{12,r}e^{i\phi}
e^{-\gamma_1(t-\tau)}.
\end{equation}
Using the integrating-factor method, we obtain
\begin{equation}\label{eqs13}
c_{e2}(t)
=
-\Gamma_{12,r}e^{i\phi}
\int_{\tau}^{t}
e^{-\gamma_2(t-t')}
e^{-\gamma_1(t'-\tau)}
dt'.
\end{equation}
Therefore, the amplitude can be written in the form
\begin{equation}\label{eqs14}
	c_{e2}(t)=e^{i\phi}F_0(t),
\end{equation}
where $F_0(t)$ is independent of $\phi$. Consequently,
\begin{equation}\label{eqs15}
	|c_{e2}(t)|^2=|F_0(t)|^2,
\end{equation}
which shows that the propagation phase does not affect the population during this time interval.

For $2\tau<t<3\tau$, the first delayed feedback from QB reaches
the charger. Since
\begin{equation}\label{eqs16}
c_{e2}(t-\tau)
=
e^{i\phi}F_0(t-\tau),
\end{equation}
the equation for $c_{e1}(t)$ becomes
\begin{equation}\label{eqs17}
\frac{dc_{e1}(t)}{dt}
=
-\gamma_1c_{e1}(t)
-\Gamma_{12,l}e^{2i\phi}F_0(t-\tau).
\end{equation}
Thus, $c_{e1}(t)$ acquires a phase-dependent correction of the form
\begin{equation}\label{eqs18}
c_{e1}(t)
=
F_0^{(1)}(t)
+
e^{2i\phi}F_1^{(1)}(t),
\end{equation}
where $F_0^{(1)}(t)$ and $F_1^{(1)}(t)$ are independent of $\phi$.
Subsequent propagation and feedback processes generate higher-order
phase factors. Consequently, the amplitudes can generally be expressed
as
\begin{equation}\label{eqs19}
c_{e1}(t)
=
F_0^{(1)}(t)
+
e^{2i\phi}F_1^{(1)}(t)
+
e^{4i\phi}F_2^{(1)}(t)
+\cdots,
\end{equation}
and
\begin{equation}\label{eqs20}
c_{e2}(t)
=
e^{i\phi}F_0^{(2)}(t)
+
e^{3i\phi}F_1^{(2)}(t)
+
e^{5i\phi}F_2^{(2)}(t)
+\cdots.
\end{equation}

The above expressions reveal that the propagation phase affects the
population only through the interference between different delayed
propagation processes. For example,
\begin{equation}\label{eqs21}
\begin{aligned}
|c_{e2}(t)|^2
={}&
|F_0^{(2)}(t)|^2
+
|F_1^{(2)}(t)|^2
+
2\mathrm{Re}
\left[
F_0^{(2)*}(t)
F_1^{(2)}(t)
e^{2i\phi}
\right]
+\cdots.
\end{aligned}
\end{equation}

In the large-delay regime,
\begin{equation}\label{eqs22}
\tau\gg\gamma_1^{-1},\gamma_2^{-1},
\end{equation}
the excitation amplitudes are strongly attenuated before the delayed
feedback returns to the emitters. In particular,
\begin{equation}\label{eqs23}
|c_{e1}(\tau)|
=
e^{-\gamma_1\tau}
\ll1.
\end{equation}
As a result, each additional round-trip propagation introduces an
additional exponential attenuation. The magnitude of the $n$th-order
feedback contribution therefore scales as
\begin{equation}\label{eqs24}
	|F_n|
	\sim
	e^{-n(\gamma_1+\gamma_2)\tau},
\end{equation}
up to $\tau$-independent prefactors.

Consequently, for sufficiently large $\tau$,
\begin{equation}\label{eqs25}
|F_{n+1}|\ll |F_n|,
\end{equation}
and the dynamics is dominated by the first propagation process,
\begin{equation}\label{eqs26}
c_{e2}(t)
\simeq
e^{i\phi}F_0^{(2)}(t).
\end{equation}
The corresponding population is therefore
\begin{equation}\label{eqs27}
	|c_{e2}(t)|^2
	\simeq
	|F_0^{(2)}(t)|^2,
\end{equation}
which is independent of $\phi$.

Hence, in the large-delay regime, the propagation phase mainly appears
as an overall phase factor of the dominant single-propagation amplitude,
while the higher-order phase-dependent interference terms are strongly
suppressed by the exponential attenuation of delayed feedback.
Therefore, the population dynamics becomes nearly insensitive to the
propagation phase $\phi$.

\section{III. Exact analytical solution for $c_{ej}(t)$ and $P_{s2}(t)$}

From the perspective of the analytical solution, the dynamical behaviors of the charger and the QB can be understood more clearly and intuitively. In this section, we employ the Laplace transformation to derive the analytical expressions for $c_{ej}(t)$ and $P_{s2}(t)$, thereby explicitly revealing that the energy transfer process depends on the time delay $\tau$.

\subsection{A. Exact analytical solution for $c_{ej}(t)$}

When we set $\phi = 0$, Eq.~(\ref{eqs7}) simplifies to

\begin{equation}\label{eqs28}
\begin{aligned}
\frac{dc_{e1}(t)}{dt}
&=-\frac{\Gamma_{1}}{2}c_{e1}(t)
-\Gamma_{12,l}c_{e2}(t-\tau)\Theta(t-\tau),\\
\frac{dc_{e2}(t)}{dt}
&=-\frac{\Gamma_{2}+\Gamma_{es}}{2}c_{e2}(t)
-\Gamma_{12,r}c_{e1}(t-\tau)\Theta(t-\tau).
\end{aligned}
\end{equation}
Assuming that $c_{e1}(0)=1$ and $c_{e2}(0)=0$, we define the Laplace transforms as
$C_{e1}(s)=\int_0^\infty c_{e1}(t)e^{-st}\,dt$ and
$C_{e2}(s)=\int_0^\infty c_{e2}(t)e^{-st}\,dt$.
Using the delay property
$\mathcal{L}\{c(t-\tau)\Theta(t-\tau)\}=e^{-s\tau}C(s)$,
we obtain
\begin{equation}\label{eqs29}
\begin{aligned}
sC_{e1}(s)-1
&=-\frac{\Gamma_1}{2}C_{e1}(s)
-\Gamma_{12,l}e^{-s\tau}C_{e2}(s),\\
sC_{e2}(s)
&=-\frac{\Gamma_2+\Gamma_{es}}{2}C_{e2}(s)
-\Gamma_{12,r}e^{-s\tau}C_{e1}(s).
\end{aligned}
\end{equation}
Rearranging Eq.~(\ref{eqs29}), there is
\begin{equation}\label{eqs30}
\begin{aligned}
\left(s+\frac{\Gamma_1}{2}\right)C_{e1}(s)
+\Gamma_{12,l}e^{-s\tau}C_{e2}(s)
&=1,\\
\Gamma_{12,r}e^{-s\tau}C_{e1}(s)
+\left(s+\frac{\Gamma_2+\Gamma_{es}}{2}\right)C_{e2}(s)
&=0.
\end{aligned}
\end{equation}
From the second equation in Eq.~(\ref{eqs30}), we have
\begin{equation}\label{eqs31}
C_{e1}(s)
=
-\frac{s+\frac{\Gamma_2+\Gamma_{es}}{2}}{\Gamma_{12,r}}e^{s\tau}C_{e2}(s).
\end{equation}
Substituting Eq.~(\ref{eqs31}) into the first equation in Eq.~(\ref{eqs30}), there is
\begin{equation}\label{eqs32}
\begin{aligned}
&\left(s+\frac{\Gamma_1}{2}\right)
\left[-\frac{s+\frac{\Gamma_2+\Gamma_{es}}{2}}{\Gamma_{12,r}}e^{s\tau}C_{e2}(s)\right]
+\Gamma_{12,l}e^{-s\tau}C_{e2}(s)=1.
\end{aligned}
\end{equation}
Multiplying Eq.~(\ref{eqs32})  both sides by $\Gamma_{12,r}e^{-s\tau}$,
\begin{equation}\label{eqs33}
\begin{aligned}
-\left(s+\frac{\Gamma_1}{2}\right)
\left(s+\frac{\Gamma_2+\Gamma_{es}}{2}\right)C_{e2}(s)
+\Gamma_{12,l}\Gamma_{12,r}e^{-2s\tau}C_{e2}(s)
=
\Gamma_{12,r}e^{-s\tau}.
\end{aligned}
\end{equation}
Thus,
\begin{equation}\label{eqs34}
C_{e2}(s)
=
\frac{-\Gamma_{12,r}e^{-s\tau}}
{
	\left(s+\frac{\Gamma_1}{2}\right)\left(s+\frac{\Gamma_2+\Gamma_{es}}{2}\right)
	-\Gamma_{12,l}\Gamma_{12,r}e^{-2s\tau}
}.
\end{equation}
Rewrite
$\frac{1}{A-B}=\sum_{n=0}^{\infty}\frac{B^n}{A^{n+1}}$,
with
$
A=\left(s+\frac{\Gamma_1}{2}\right)\left(s+\frac{\Gamma_2+\Gamma_{es}}{2}\right),
B=\Gamma_{12,l}\Gamma_{12,r}e^{-2s\tau}
$,  the analytical expression of $C_{e2}(s)$ becomes
\begin{equation}\label{eqs35}
\begin{aligned}
C_{e2}(s)
&=
-\Gamma_{12,r}e^{-s\tau}
\sum_{n=0}^{\infty}
\frac{
	\left(\Gamma_{12,l}\Gamma_{12,r}\right)^n e^{-2ns\tau}
}{
\left[\left(s+\frac{\Gamma_1}{2}\right)\left(s+\frac{\Gamma_2+\Gamma_{es}}{2}\right)\right]^{n+1}
}.
\end{aligned}
\end{equation}

We first rewrite the expression by collecting the exponential delay factors,
\begin{equation}\label{eqs36}
\begin{aligned}
C_{e2}(s)
&=
-\Gamma_{12,r}
\sum_{n=0}^{\infty}
\left(\Gamma_{12,l}\Gamma_{12,r}\right)^n
\frac{
	e^{-s(2n+1)\tau}
}{
\left[\left(s+\frac{\Gamma_1}{2}\right)\left(s+\frac{\Gamma_2+\Gamma_{es}}{2}\right)\right]^{n+1}
}.
\end{aligned}
\end{equation}
The inverse Laplace transform of the basic kernel is
\begin{equation}\label{eqs37}
\begin{aligned}
\mathcal{L}^{-1}
\left[
\frac{1}{
	\left(s+\frac{\Gamma_1}{2}\right)\left(s+\frac{\Gamma_2+\Gamma_{es}}{2}\right)
}
\right]
&=\mathcal{G}(t),
\end{aligned}
\end{equation}
where $\mathcal{G}(t)=
[\exp\!\left(-\frac{\Gamma_1}{2}t\right)
-
\exp\!\left(-\frac{\Gamma_2+\Gamma_{es}}{2}t\right)]/
(\frac{\Gamma_2+\Gamma_{es}}{2}-\frac{\Gamma_1}{2})$ is the time-domain response function.
Using the Laplace shift property
$
\mathcal{L}^{-1}\{e^{-as}F(s)\}
=
f(t-a)\Theta(t-a)
$ 
with
$
\mathcal{L}^{-1}\{F(s)\}
=
f(t),
$
each delay factor \(e^{-s(2n+1)\tau}\) corresponds to a time shift.
In addition,  the power of the kernel in the Laplace domain corresponds to convolution in the time domain,
\begin{equation}\label{eqs38}
\mathcal{L}^{-1}\left[\frac{1}{[(s+\frac{\Gamma_1}{2})(s+\frac{\Gamma_2+\Gamma_{es}}{2})]^{n+1}}\right]
=
\mathcal{G}^{\star(n+1)}(t),
\end{equation}
where $\mathcal{G}^{\star(n+1)}(t)=\int_{0}^{t}\mathcal{G}(t-t')\mathcal{G}^{\star (n)}(t')dt'$ with $\mathcal{G}^{\star (0)}(t)=\delta(t)$. Here, $\star$ denotes the convolution operation.
Combining the shift property and convolution theorem, the final time-domain solution is
\begin{equation}\label{eqs39}
\begin{aligned}
c_{e2}(t)
=
-\Gamma_{12,r}
\sum_{n=0}^{\infty}
\left(\Gamma_{12,l}\Gamma_{12,r}\right)^n
\mathcal{G}^{\star(n+1)}(t-(2n+1)\tau)
\Theta(t-(2n+1)\tau).
\end{aligned}
\end{equation}

Consider the specific case where $\Gamma_{j,l}=\Gamma_{j,r}=\Gamma_j/2$, in which the charger and the QB are symmetrically coupled to the left- and right-propagating modes of the waveguide. In this case, Eq.~\eqref{eqs39} simplifies to
\begin{equation}\label{eqs40}
\begin{aligned}
c^{\mathrm{NI}}_{e2}(t)
&=
-\frac{\sqrt{\Gamma_1\Gamma_2}}{2}
\sum_{n=0}^{\infty}
\left(\frac{\Gamma_1\Gamma_2}{4}\right)^n 
\mathcal{G}^{\star(n+1)}(t-(2n+1)\tau)
\Theta(t-(2n+1)\tau).
\end{aligned}
\end{equation}

When $\Gamma_{j,r}=\Gamma_{j}$ and $\Gamma_{j,l}=0$, the system is unidirectionally coupled to the right-propagating mode of the waveguide, and Eq.~\eqref{eqs39} simplifies to
\begin{equation}\label{eqs41}
c^{\mathrm{NRI}}_{e2}(t)
=
-\sqrt{\Gamma_1\Gamma_2}\,
\mathcal{G}\!\bigl(t-\tau\bigr)\,
\Theta\!\bigl(t-\tau\bigr).
\end{equation}

To further obtain the analytical form of  $c_{e1}(t)$, rewrite the differential form of  $c_{e1}(t)$ in formula Eq.~\eqref{eqs28} as

\begin{equation}\label{eqs42}
\begin{aligned}
\frac{d}{dt}[e^{\frac{\Gamma_1 t}{2}}c_{e1}(t)]
&=
-\Gamma_{12,l}e^{\frac{\Gamma_1 t}{2}}c_{e2}(t-\tau)\Theta(t-\tau).
\end{aligned}
\end{equation}
Integrating the Eq.~\eqref{eqs42} yields
\begin{equation}\label{eqs43}
\begin{aligned}
c_{e1}(t)
&=e^{-\frac{\Gamma_1 t}{2}}
[1-\Gamma_{12,l}\int_{0}^{t}e^{\frac{\Gamma_1 t'}{2}}c_{e2}(t'-\tau)\Theta(t'-\tau)dt']\\
&=e^{-\frac{\Gamma_1 t}{2}}
[1-\Gamma_{12,l}\int_{\tau}^{t}e^{\frac{\Gamma_1 t'}{2}}c_{e2}(t'-\tau)dt'],
\end{aligned}
\end{equation}
substituting Eq.~\eqref{eqs39} into  Eq.~\eqref{eqs43}, we obtain the exact analytical form for $c_{e1}(t)$ as
\begin{equation}\label{eqs44}
\begin{aligned}
c_{e1}(t)
=e^{-\frac{\Gamma_1 t}{2}}\{1
+\Gamma_{12,l}\Gamma_{12,r}
\sum_{n=0}^{\infty}
\left(\Gamma_{12,l}\Gamma_{12,r}\right)^n\int_{(2n+2)\tau}^{t}e^{\frac{\Gamma_1 t'}{2}}
\mathcal{G}^{\star(n+1)}(t'-(2n+2)\tau)
dt'\}.
\end{aligned}
\end{equation}
Perform a variable substitution as $u=t'-(2n+2)\tau$, there is

\begin{equation}\label{eqs45}
\begin{aligned}
c_{e1}(t)
=e^{-\frac{\Gamma_1 t}{2}}+\{
e^{-\frac{\Gamma_1 t}{2}}\Gamma_{12,l}\Gamma_{12,r}
\sum_{n=0}^{\infty}
\left(\Gamma_{12,l}\Gamma_{12,r}\right)^n e^{\Gamma_1 (n+1)\tau}\int_{0}^{t-(2n+2)\tau}e^{\frac{\Gamma_1 u}{2}}
\mathcal{G}^{\star(n+1)}(u)
du\}\Theta(t-(2n+2)\tau).
\end{aligned}
\end{equation}

\subsection{B. Exact analytical solution for $P_{s2}(t)$}

The population of state $\vert s_2\rangle$ is defined by the probability flux
$
\frac{dP_{s2}(t)}{dt}
=
\Gamma_{es} |c_{e2}(t)|^2,
$
which gives
\begin{equation}\label{eqs46}
P_{s2}(t)
=
\Gamma_{es} \int_0^t |c_{e2}(t')|^2 dt'.
\end{equation}
Substituting Eq.~\eqref{eqs39} into  Eq.~\eqref{eqs46}, we obtain the exact analytical form
\begin{equation}\label{eqs47}
\begin{aligned}
P_{s2}(t)
&=
\Gamma_{es} \int_0^t
\left|
\sum_{n=0}^{\infty}
(\Gamma_{12,l}\Gamma_{12,r})^n
(-\Gamma_{12,r})  
\mathcal{G}^{\star(n+1)}(t'-(2n+1)\tau)
\Theta(t'-(2n+1)\tau)
\right|^2 dt'
\\
&=
\Gamma_{es}
\sum_{n,m=0}^{\infty}
\int_0^t A_n(t')A_m^*(t')\,dt',
\end{aligned}
\end{equation}
where
$
A_n(t')
=
(\Gamma_{12,l}\Gamma_{12,r})^n
(-\Gamma_{12,r})  
\mathcal{G}^{\star(n+1)}(t'-(2n+1)\tau)
\Theta(t'-(2n+1)\tau).
$ 
Using the property of the Heaviside function,
only terms with $t>(2n+1)\tau$ contribute, hence
\begin{equation}\label{eqs48}
P_{s2}(t)
=
\Gamma_{es}
\sum_{n,m=0}^{\lfloor \frac{t/\tau-1}{2} \rfloor}
\int_0^t
A_n(t')A_m^*(t')\,dt'.
\end{equation}
This expression is exact and fully captures all delay-induced
multiple scattering and feedback processes in the system.

\section{IV. Optimal Coupling Regime for Maximizing the Steady-State Population of the state $\vert S_2\rangle$ in the case of $\tau=0$}

The coupling strength between each transition channel of the emitters and the waveguide directly determines the direction of energy flow.
In this section, we investigate the parameter regime that maximizes the steady-state population of the state $\vert s_2\rangle$ for the case $\tau=0$. Under this condition, Eq.~\eqref{eqs34} reduces to

\begin{equation}\label{eqs49}
C_{e2}(s)
=
\frac{-\Gamma_{12,r}}
{
	\left(s+\frac{\Gamma_1}{2}\right)\left(s+\frac{\Gamma_2+\Gamma_{es}}{2}\right)
	-\Gamma_{12,l}\Gamma_{12,r}
}.
\end{equation}
Expanding the denominator, we obtain
\begin{equation}\label{eqs50}
C_{e2}(s)=\frac{-\Gamma_{12,r}}{s^2+\mathcal{A}s+\mathcal{B}},
\end{equation}
\begin{figure}[htbp]
	\centering
	\resizebox{1\columnwidth}{!}{
		\includegraphics{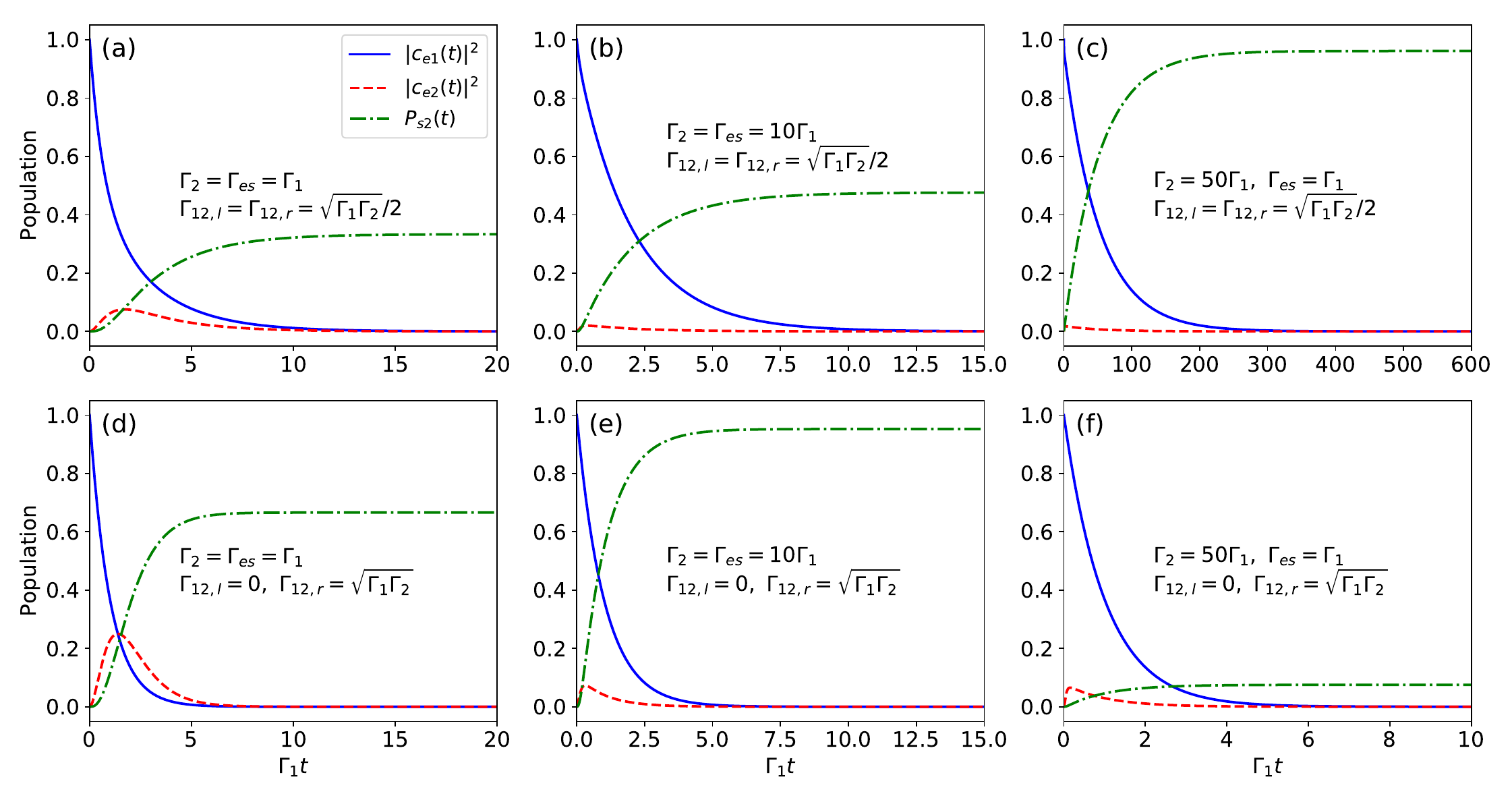}
	}
	\vspace{-10pt}
	\renewcommand\figurename{\textbf{FIG.}}
	\caption[S1]{Time evolution of the populations of the charger, characterized by the probability amplitude $|c_{e1}(t)|^2$, and of the QB, characterized by $|c_{e2}(t)|^2$ and $P_{s2}(t)$. Panel (a)-Panel (c) correspond to the RI case, whereas Panel (d)-Panel (f) correspond to the NRI case.  Other parameter is $\tau=0$.}
	\label{fig.S2}
\end{figure}
where
$
\mathcal{A}=\frac{\Gamma_1+\Gamma_2+\Gamma_{es}}{2}, \quad
\mathcal{B}=\frac{\Gamma_1(\Gamma_2+\Gamma_{es})}{4}-\Gamma_{12,l}\Gamma_{12,r}.
$
By evaluating the integral using the poles of the denominator, the result can be expressed in closed form as
$
\int_0^\infty \left| \mathcal{L}^{-1}\left\{\frac{1}{s^2+\mathcal{A}s+\mathcal{B}}\right\} \right|^2 dt
=
\frac{1}{2\mathcal{A}\mathcal{B}},
$
we obtain
\begin{equation}\label{eqs51}
\int_0^\infty |c_{e2}(t)|^2 dt
=
\Gamma_{12,r}^2 \cdot \frac{1}{2\mathcal{A}\mathcal{B}}.
\end{equation}
Substituting $\mathcal{A}$ and $\mathcal{B}$ into Eq.~\eqref{eqs51}, yields
\begin{equation}\label{eqs52}
\int_0^\infty |c_{e2}(t)|^2 dt
=
\frac{\Gamma_{12,r}^2}
{\left(\Gamma_1+\Gamma_2+\Gamma_{es}\right)
	\left[
	\frac{\Gamma_1(\Gamma_2+\Gamma_{es})}{4}
	-\Gamma_{12,l}\Gamma_{12,r}
	\right]}.
\end{equation}
Finally, substitute  Eq.~\eqref{eqs52} into
\begin{equation}\label{eqs53}
P_{s2}(t\rightarrow\infty)|_{\tau=0}
=
\Gamma_{es} \int_0^\infty |c_{e2}(t)|^2 dt,
\end{equation}
we obtain
\begin{equation}\label{eqs54}
P_{s2}(t\rightarrow\infty)|_{\tau=0}
=
\frac{4\Gamma_{es} \Gamma_{12,r}^2}
{\left(\Gamma_1+\Gamma_2+\Gamma_{es}\right)
	\left[
	\Gamma_1(\Gamma_2+\Gamma_{es})
	-4\Gamma_{12,l}\Gamma_{12,r}
	\right]}.
\end{equation}

When $\Gamma_{j,l}=\Gamma_{j,r}=\Gamma_j/2$, corresponding to the RI case,  we have
\begin{equation}\label{eqs55}
\begin{aligned}
&	P_{s2}(t\rightarrow\infty)|_{\tau=0} =\frac{ \Gamma_2 }
{ 	\Gamma_1 + \Gamma_2 + \Gamma_{es} }=\frac{ 1 }
{ 1 +\frac{\Gamma_1 + \Gamma_{es}}{\Gamma_2}}.
\end{aligned}
\end{equation}
According to Eq.~\eqref{eqs55}, it can be readily seen that the high-population region is predominantly located in the parameter regime $\Gamma_2 \gg \Gamma_1+\Gamma_{es}$.

When $\Gamma_{j,r}=\Gamma_{j}$ and $\Gamma_{j,l}=0$, corresponding to the NRI case,  there is

\begin{equation}\label{eqs56}
\begin{aligned}
&	P_{s2}(t\rightarrow\infty)|_{\tau=0} =\frac{ 4\Gamma_2\Gamma_{es} }
{( \Gamma_2 + \Gamma_{es})( \Gamma_1 + \Gamma_2 + \Gamma_{es}) }=\underbrace{\frac{4\Gamma_2\Gamma_{es}}{(\Gamma_2+\Gamma_{es})^2}}_{\leq 1}
\cdot
\underbrace{\frac{\Gamma_2+\Gamma_{es}}{\Gamma_1+\Gamma_2+\Gamma_{es}}}_{<1},
\end{aligned}
\end{equation}
From Eq.~\eqref{eqs56}, it follows that the high-population region predominantly occurs in the regime $\Gamma_2 = \Gamma_{es} \gg \Gamma_1$.

In Fig.~\ref{fig.S2}, we plot the probability amplitudes $|c_{e1}(t)|^2$, $|c_{e2}(t)|^2$, and $P_{s2}$ as functions of $\Gamma_1 t$. It is evident that, for the RI case, efficient steady-state energy charging is achieved only in the regime $\Gamma_2 \gg \Gamma_1 + \Gamma_{es}$, as illustrated in Fig.~\ref{fig.S2}(c).
In contrast, for the NRI case, the optimal condition shifts to $\Gamma_2 = \Gamma_{es} \gg \Gamma_1$, as shown in Fig.~\ref{fig.S2}(e). These numerical results are in excellent agreement with the previous theoretical analysis presented in Eqs.~\eqref{eqs55} and \eqref{eqs56}, respectively.
By comparing Fig.~\ref{fig.S2}(a)- Fig.~\ref{fig.S2}(c) with Fig.~\ref{fig.S2}(d)- Fig.~\ref{fig.S2}(f), we observe that the presence of nonreciprocal interaction between the charger and the QB significantly accelerates the approach to the steady-state charging regime. This enhancement arises because, while keeping the overall coupling strength unchanged, the nonreciprocal configuration effectively strengthens the interaction between the charger and the QB, thereby facilitating faster energy transfer and charging dynamics.

From a more physical perspective, we clarify why the decay rate $\Gamma_{es}$ associated with the charging channel $\vert e_2\rangle \rightarrow \vert s_2\rangle$ cannot be increased arbitrarily to achieve efficient charging. Specifically, the energy transfer process can be represented as
$
\vert 0, e_1, g_2\rangle 
\xrightarrow{\Gamma_1}
\vert 1, g_1, g_2\rangle 
\xrightarrow{\Gamma_2}
\vert 0, g_1, e_2\rangle
\xrightarrow{\Gamma_{es}}
\vert 0, g_1, s_2\rangle.
$
While $\Gamma_{es}$ opens an irreversible decay channel from $\vert e_2\rangle$ to $\vert s_2\rangle$, it does not directly enhance the effective excitation of $\vert e_2\rangle$ induced by the charger and QB interaction. Instead, an increase in $\Gamma_{es}$ reduces the effective lifetime of $\vert e_2\rangle$, leading to a broadening of its spectral linewidth and a concomitant suppression of the resonant excitation efficiency.
From a scattering perspective, the state $\vert e_2\rangle$ behaves as an intermediate resonance whose complex energy pole is shifted to $\omega_{2} - i(\Gamma_2+\Gamma_{es})/2$. As $\Gamma_{es}$ increases, this resonance becomes increasingly overdamped, reducing its spectral weight on the real frequency axis and thus suppressing the probability amplitude buildup in $\vert e_2\rangle$.
In this sense, the role of $\Gamma_{es}$ is twofold: it enhances the branching ratio toward $\vert s_2\rangle$, while simultaneously weakening the population accumulation in $\vert e_2\rangle$ through a quantum Zeno-like dynamical suppression of the effective excitation process \cite{PhysRevA.41.2295, PhysRevLett.89.080401}. In the large-$\Gamma_{es}$ regime, the intermediate state is strongly damped before a significant excitation can build up, which limits the overall population transfer.
Consequently, although $\Gamma_{es}$ provides a faster charging channel $\vert e_2\rangle \rightarrow \vert s_2\rangle$, the steady-state population in $\vert s_2\rangle$ does not increase monotonically with $\Gamma_{es}$, since it is ultimately constrained by the suppressed occupation of the intermediate resonant state $\vert e_2\rangle$.

\section{V.  Charging Dynamics: RI versus NRI} 
In the main text, we compared the charging speed between the NRI and RI cases, with each system operating under its respective optimal coupling regime. Here, we further provide a more rigorous comparison of the differences between the two cases by considering the same set of coupling parameters.

\begin{figure}[htbp]
	\centering
	\resizebox{0.9\columnwidth}{!}{
		\includegraphics{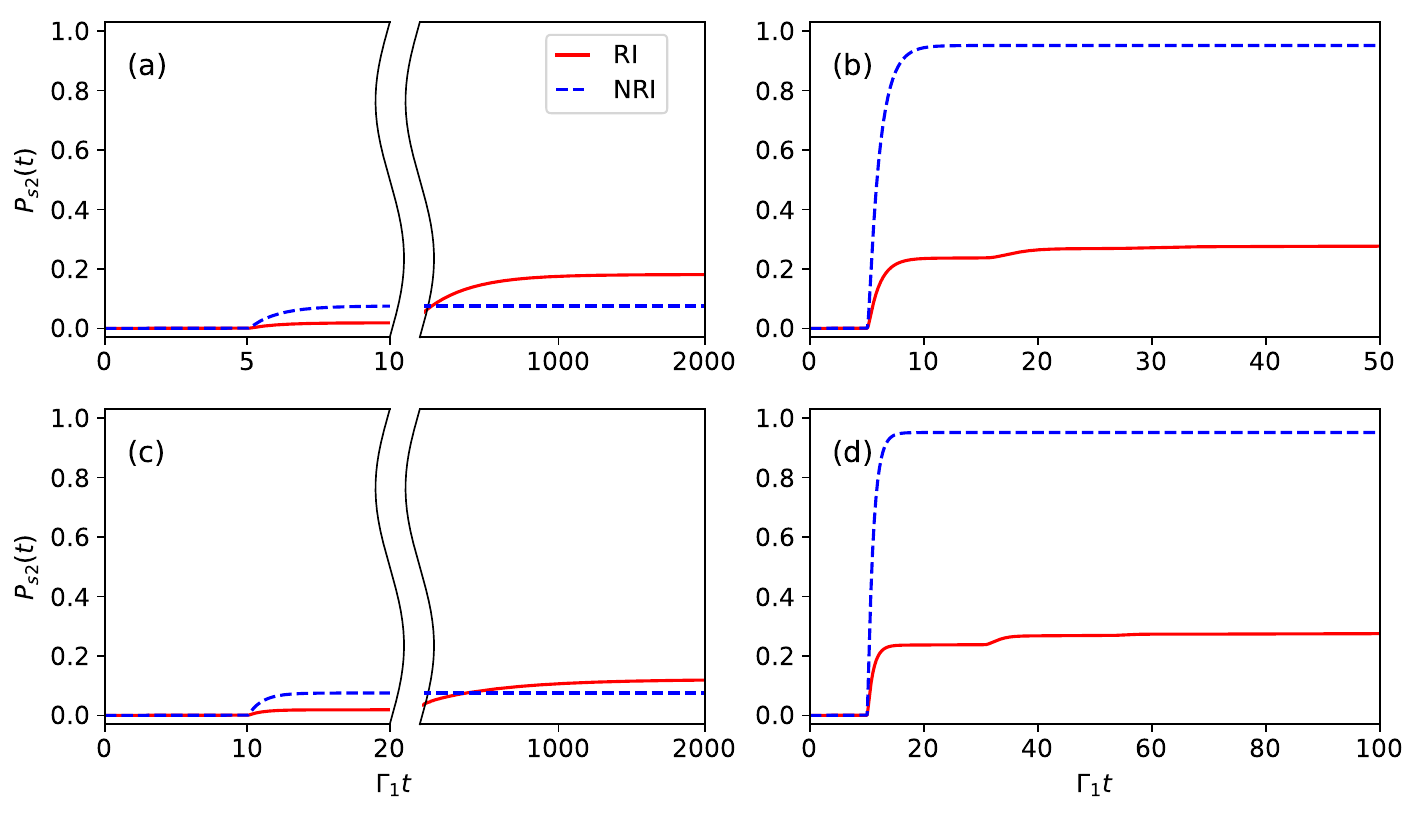}
	}
	\vspace{-10pt}
	\renewcommand\figurename{\textbf{FIG.}}
	\caption[S1]{Time evolution of $P_{s2}(t)$ for the RI (red solid line) and NRI (blue dashed line) cases. Panels (a) and (b) correspond to $\tau=5/\Gamma_1$, while panels (c) and (d) correspond to $\tau=10/\Gamma_1$. For panels (a) and (c), we choose $\Gamma_2=50\Gamma_1$ and $\Gamma_{es}=\Gamma_1$, whereas for panels (b) and (d), we choose $\Gamma_2=\Gamma_{es}=10\Gamma_1$.
	}
	\label{fig.S3}
\end{figure}

In Fig.~\ref{fig.S3}, we investigate the time evolution of $P_{s2}(t)$ for both the RI and NRI cases. For the same time delays, i.e., $\tau=5/\Gamma_1$ in Fig.~\ref{fig.S3}(a) and Fig.~\ref{fig.S3}(b), and $\tau=10/\Gamma_1$ in Fig.~\ref{fig.S3}(c) and Fig.~\ref{fig.S3}(d), the NRI case completes the charging process earlier than the RI case, regardless of the specific parameter choices. We further observe that, once the coupling parameters are fixed, the steady-state population in the NRI case remains unaffected by the time delay, which is consistent with the conclusion discussed in the main text. In contrast, for the RI case, when $\tau\neq0$, the optimal coupling regime obtained for $\tau=0$ is no longer the optimal choice for charging. This can be seen from the fact that the steady-state populations in Fig.~\ref{fig.S3}(b) and Fig.~\ref{fig.S3}(d) are higher than those in Fig.~\ref{fig.S3}(a) and Fig.~\ref{fig.S3}(c), respectively. 
This behavior can be understood as follows. For $\tau=0$, the energy transfer between the charger and the QB is instantaneous, and the charging dynamics are determined solely by the competition among the local coupling rates. In this Markovian limit, a large $\Gamma_2$ allows the QB to rapidly absorb the energy released by the charger, while the charging performance is constrained by the energy supply rate $\Gamma_1$ and the internal charging rate $\Gamma_{es}$. Therefore, the optimal charging condition is obtained as $\Gamma_2\gg\Gamma_1+\Gamma_{es}$. However, for finite propagation delay ($\tau\neq0$), the energy transfer becomes a non-Markovian process, where the QB is driven by the delayed waveguide field rather than the instantaneous emission from the charger. Consequently, the charging dynamics are no longer determined solely by the coupling rates, but also by the interplay between the propagation delay and the response time of the QB. When the QB responds much faster than the arrival of the delayed field, further increasing $\Gamma_2$ cannot enhance the charging performance, and the optimal coupling condition deviates from the Markovian limit. Therefore, the finite propagation delay modifies the optimal charging regime by introducing an additional timescale associated with the waveguide-mediated feedback.

\section{VI. Effect of Time Delay on the Steady-State Population of $\vert S_2\rangle$ in the RI and NRI Cases}

Since the impact of the charging distance on the system efficiency is not a priori clear, it is necessary to analyze the effect of the time delay on the steady-state population of state $\vert s_2\rangle$.

\subsection{A. Steady-state analysis for the RI case}

Substituting Eq.~\eqref{eqs40} into Eq.~\eqref{eqs46}, we have
\begin{equation}\label{eqs57}
P_{s2}(t) = \Gamma_{es} \int_0^t |c^{\mathrm{RI}}_{e2}(t')|^2 dt'
= \frac{\Gamma_1 \Gamma_2 \Gamma_{es}}{4} \int_0^t \Biggl| \sum_{n=0}^{\infty} f_n(t') \Biggr|^2 dt'=\frac{\Gamma_1 \Gamma_2 \Gamma_{es}}{4} \int_0^t [\sum_{n=0}^{\infty} |f_n(t')|^2 + \sum_{n\neq m} f_n(t') f_m^*(t')] dt',
\end{equation}
where $f_n(t') = \left(\frac{\Gamma_1 \Gamma_2}{4}\right)^n \mathcal{G}^{\star(n+1)}(t'-(2n+1)\tau) \Theta(t'-(2n+1)\tau)$.  In Eq.~\eqref{eqs57}, $\sum_n |f_n(t')|^2$ represent the single-path terms, each term can be shifted by $u = t'-(2n+1)\tau$, in the long-time limit, yielding
\begin{equation}\label{eqs58}
\int_{(2n+1)\tau}^{\infty} |f_n(t')|^2 dt' = \int_0^{\infty} \left| \left(\frac{\Gamma_1 \Gamma_2}{4}\right)^n \mathcal{G}^{\star(n+1)}(u) \right|^2 du,
\end{equation}
which is independent of $\tau$. While $\sum_{n\neq m} f_n(t') f_m^*(t')$ represent the cross-path interference terms, the different delays $(2n+1)\tau-(2m+1)\tau$ cannot be simultaneously removed, so these terms retain a residual dependence on $\tau$. The same conclusion can be seen from the additional frequency-domain perspective, Eq.~\eqref{eqs34} simplified as

\begin{equation}\label{eqs59}
C_{e2}(s)=-\dfrac{\sqrt{\Gamma_{1}\Gamma_{2}}e^{-s\tau}}{2[(s+\frac{\Gamma_1}{2})(s+\frac{\Gamma_2+\Gamma_{es}}{2})]-\frac{\Gamma_1\Gamma_2}{2} e^{-2s\tau}}.
\end{equation}
It is clear from Eq.~(\ref{eqs59}) that the poles of $C_{e2}(s)$ are determined by the denominator, which explicitly depends on $\tau$. Consequently, the steady-state population of the state $\vert s_2 \rangle$ also exhibits a dependence on $\tau$, in agreement with the time-domain analysis.

\subsection{B.  Steady-state analysis for the NRI case}

Substitute Eq.~\eqref{eqs41} into Eq.~\eqref{eqs46}, we have
\begin{equation}\label{eqs60}
P_{s2}(t) = \Gamma_{es} \int_0^t |c^{\mathrm{NRI}}_{e2}(t')|^2 \, dt'=\Gamma_1 \Gamma_2\Gamma_{es} \int_0^t  \, |\mathcal{G}(t'-\tau)|^2 \, \Theta(t'-\tau) \, dt'.
\end{equation}
Therefore,
the steady-state probability is defined as
\begin{equation}\label{eqs61}
P_{s2}(t\rightarrow\infty) = \Gamma_{es} \int_0^\infty |c^{\mathrm{NRI}}_{e2}(t')|^2 \, dt'
= \Gamma_1 \Gamma_2\Gamma_{es} \int_0^\infty  \, |\mathcal{G}(t'-\tau)|^2 \, \Theta(t'-\tau) \, dt',
\end{equation}
since $\Theta(t'-\tau) = 0$ for $t' < \tau$, the lower limit of the integral can be replaced by $\tau$:
\begin{equation}\label{eqs62}
P_{s2}(t\rightarrow\infty) = \Gamma_1 \Gamma_2 \Gamma_{es} \int_\tau^\infty |\mathcal{G}(t'-\tau)|^2 \, dt'.
\end{equation}
Perform a change of variable:
\begin{equation}\label{eqs63}
u = t' - \tau \quad \Rightarrow \quad dt' = du, \quad t' = u + \tau,
\end{equation}
the integration limits transform as
\begin{equation}\label{eqs64}
t' = \tau \Rightarrow u = 0, \quad t' = \infty \Rightarrow u = \infty,
\end{equation}
so that
\begin{equation}\label{eqs65}
P_{s2}(t\rightarrow\infty) = \Gamma_1 \Gamma_2 \Gamma_{es} \int_0^\infty |\mathcal{G}[(u+\tau)-\tau]|^2  du
= \Gamma_1 \Gamma_2 \Gamma_{es} \int_0^\infty |\mathcal{G}(u)|^2  du.
\end{equation}
The time delay $\tau$ only shifts the onset of $c^{\mathrm{NRI}}_{e2}(t)$ in time, but the total accumulated probability (the integral) is unchanged. Thus, the steady-state value is unaffected by $\tau$, although the transient dynamics are delayed. Also, from the frequency-domain perspective, Eq.~\eqref{eqs34} simplified as

\begin{equation}\label{eqs66}
C_{e2}(s)=-\dfrac{\sqrt{\Gamma_{1}\Gamma_{2}}e^{-s\tau}}{(s+\frac{\Gamma_1}{2})(s+\frac{\Gamma_2+\Gamma_{es}}{2})},
\end{equation}
we can obtain the  pole structure as $s=-\Gamma_1/2$ and $s=-(\Gamma_2+\Gamma_{es})/2$, this confirms that the steady-state probability is independent of the time delay $\tau$, consistent with the time-domain analysis.

The physical picture is as follows. For the RI case, photons can propagate in both directions. As a result, part of the energy emitted by the charger leaks into the left-moving mode, while the remaining part propagates toward the QB. Meanwhile, photons scattered by the QB can propagate back to the charger, forming a coherent feedback loop. The time delay $\tau$ enters this loop through propagation phases and modifies the interference conditions of multiple scattering processes. Consequently, the effective decay dynamics, the fraction of energy leaking from the left end of the waveguide, and the energy transfer efficiency to the QB all become $\tau$-dependent, leading to a delay-dependent steady-state population of state $\vert s_2\rangle$.
In contrast, for the NRI case, the energy emitted by the charger propagates only along the right-moving mode. No energy is emitted into the left-moving mode, and no photons are reflected back to the charger. Therefore, no coherent feedback loop is formed in the system. The propagation time delay $\tau$ merely shifts the arrival time of the excitation at the QB without altering the total transferred energy. As a result, the steady-state population of state $\vert s_2\rangle$ is independent of $\tau$.

\section{VII.  Analytical Expression for the Output Field in the Waveguide}

We investigate the time-dependent behavior of the output field in the waveguide to quantify the photons escaping from the system. This framework provides a natural and experimentally feasible method to monitor the emitted energy at the waveguide termination. By performing the Fourier transform from momentum space to real space, the field annihilation operator at position $x$ can be written as \cite{PhysRevA.31.3761}

\begin{equation}\label{eqs67}
c_{x}(t)=\dfrac{1}{\sqrt{2\pi}}\sum_{\alpha=l,r}\int_{-\infty}^{+\infty}d{k_{\alpha}}
c_{k_{\alpha}}(t) e^{ik_{\alpha} x}.
\end{equation}

To derive the real-space field amplitude in Eq (\ref{eqs67}), substituting the formal solution of $c_{k_{\alpha}}(t)$ in Eq (\ref{eqs4}), one obtains

\begin{eqnarray}\label{eqs68}
c_{x}(t)&&=\dfrac{-i}{\sqrt{2\pi}}\int_{0}^{t}dt'\int_{-\infty}^{+\infty}dk_{r}  [g_{1,{r}}e^{-ik_{r}x_1} c_{e1}(t')+g_{2,{r}}e^{-ik_{r}x_2}c_{e2}(t')] e^{-i\Delta_{k_{r}} (t-t')} e^{ik_{r} x} \nonumber \\&&~~~\dfrac{-i}{\sqrt{2\pi}}\int_{0}^{t}dt'\int_{-\infty}^{+\infty}dk_{l}  [g_{1,{l}}e^{-ik_{l}x_1} c_{e1}(t')+g_{2,{l}}e^{-ik_{l}x_2}c_{e2}(t')] e^{-i\Delta_{k_{l}} (t-t')} e^{ik_{l} x} \nonumber \\&&
=\dfrac{-i}{\sqrt{2\pi}v_g}\int_{0}^{t}dt'\int_{0}^{+\infty}d\omega_{k_r}  [g_{1,{r}}e^{ik_{r}(x-x_1)} c_{e1}(t')+g_{2,{r}}e^{ik_{r}(x-x_2)}c_{e2}(t')] e^{-i\Delta_{k_{r}} (t-t')}  \nonumber \\&&~~~\dfrac{-i}{\sqrt{2\pi}v_g}\int_{0}^{t}dt'\int_{0}^{+\infty}d\omega_{k_l}  [g_{1,{l}}e^{ik_{l}(x-x_1)} c_{e1}(t')+g_{2,{l}}e^{ik_{l}(x-x_2)}c_{e2}(t')] e^{-i\Delta_{k_{l}} (t-t')}  \nonumber \\&&
~~~\mathrm{substituting~the~linearized~waveguide~dispersion~relation}~ \Delta_{k_r} \simeq  (k_r-k_0) v_g~\mathrm{and}~ \Delta_{k_l} \simeq  - (k_l+k_0) v_g\nonumber \\&&
=\dfrac{-i}{\sqrt{2\pi}v_g}\int_{0}^{t}dt' \int_{0}^{+\infty}d\omega_{k_r} \{g_{1,{r}}e^{ik_{0}(x-x_1)} c_{e1}(t') e^{-i\Delta_{k_{r}} [t-t'-(x-x_1)/v_g]}\nonumber \\&&~~~~~~~~~~~~~~~~~~~~~~~~~~~~~~~~~+g_{2,{r}}e^{ik_{0}(x-x_2)}c_{e2}(t') e^{-i\Delta_{k_{r}} [t-t'-(x-x_2)/v_g]} \}  \nonumber \\&&
~~~\dfrac{-i}{\sqrt{2\pi}v_g}\int_{0}^{t}dt' \int_{0}^{+\infty}d\omega_{k_l} \{g_{1,{l}}e^{ik_{0}(x_1-x)} c_{e1}(t') e^{-i\Delta_{k_{l}} [t-t'-(x_1-x)/v_g]}\nonumber \\&&~~~~~~~~~~~~~~~~~~~~~~~~~~~~~~~~~+g_{2,{l}}e^{ik_{0}(x_2-x)}c_{e2}(t') e^{-i\Delta_{k_{l}} [t-t'-(x_2-x)/v_g]} \}  \nonumber \\&&
=\dfrac{-i\sqrt{2\pi}}{v_g}\int_{0}^{t}dt'  \{g_{1,{r}}e^{ik_{0}(x-x_1)} c_{e1}(t') \delta[t-t'-(x-x_1)/v_g]+g_{2,{r}}e^{ik_{0}(x-x_2)}c_{e2}(t') \delta[t-t'-(x-x_2)/v_g] \}  \nonumber \\&&~~~\dfrac{-i\sqrt{2\pi}}{v_g}\int_{0}^{t}dt'  \{g_{1,{l}}e^{ik_{0}(x_1-x)} c_{e1}(t') \delta[t-t'-(x_1-x)/v_g]+g_{2,{l}}e^{ik_{0}(x_2-x)}c_{e2}(t') \delta[t-t'-(x_2-x)/v_g] \}  \nonumber \\&&
=\dfrac{-i\sqrt{2\pi}}{v_g}  [g_{1,{r}}e^{ik_{0}(x-x_1)} c_{e1}(t-x/v_g+x_1/v_g) \Theta(x-x_1) \Theta(t-x/v_g+x_1/v_g)\nonumber \\&&~~~~~~~~~~+g_{2,{r}}e^{ik_{0}(x-x_2)}c_{e2}(t-x/v_g+x_2/v_g) \Theta(x-x_2)\Theta(t-x/v_g+x_2/v_g) ]  \nonumber \\&&~~~\dfrac{-i\sqrt{2\pi}}{v_g}  [g_{1,{l}}e^{ik_{0}(x_1-x)} c_{e1}(t-x_1/v_g+x/v_g) \Theta(x_1-x) \Theta(t-x_1/v_g+x/v_g)\nonumber \\&&~~~~~~~~~~+g_{2,{l}}e^{ik_{0}(x_2-x)}c_{e2}(t-x_2/v_g+x/v_g) \Theta(x_2-x)\Theta(t-x_2/v_g+x/v_g) ].
\end{eqnarray}

Since photons escaping from the two ports of the waveguide occupy only the spatial regions $x > x_2$ and $x < x_1$, corresponding to the right- and left-propagating modes of the waveguide, respectively, the detected output field depends on the position of the detector. If the photon detector is placed to the right of the QB at position $x_r = x_2 + d$, we obtain

\begin{eqnarray}\label{eqs69}
c_{x_r}(t)&&=\dfrac{-i\sqrt{2\pi}}{v_g}  [g_{1,{r}}e^{ik_{0}(x_r-x_1)} c_{e1}(t-\tau-d/v_g) \Theta(t-\tau-d/v_g)\nonumber \\&&~~~~~~~~~~+g_{2,{r}}e^{ik_{0}(x_r-x_2)}c_{e2}(t-d/v_g) \Theta(t-d/v_g) ],
\end{eqnarray}
and if the photon detector is placed on the left side of the charger at position $x_l=x_1-d$, we have

\begin{eqnarray}\label{eqs70}
c_{x_l}(t)&&=\dfrac{-i\sqrt{2\pi}}{v_g}  [g_{1,{l}}e^{ik_{0}(x_1-x_l)} c_{e1}(t-d/v_g) \Theta(t-d/v_g)\nonumber \\&&~~~~~~~~~~+g_{2,{l}}e^{ik_{0}(x_2-x_l)}c_{e2}(t-\tau-d/v_g) \Theta(t-\tau-d/v_g) ].
\end{eqnarray}
In Eqs.~(\ref{eqs69}) and (\ref{eqs70}), the output field can be interpreted as the coherent superposition of the radiation fields emitted by the two atoms and propagated to the detection point at $x_{\alpha}$. By tuning the chiral coupling strengths between the charger and the waveguide, as well as between the QB and the waveguide, the direction of energy flow along the waveguide can be effectively controlled. By monitoring the emitted energy flow, the charging performance of the QB can be indirectly inferred.

\section{VIII.  Derivation of General Analytical Expressions for Three-level Quantum Battery Performance Indicators}

In this section, we derive the general analytical expressions for the key performance indicators of the QB in our system, including its stored energy, charging power, and ergotropy.

The stored energy of the QB is given by $\mathcal{E}(t)=\mathrm{Tr}[\rho_B(t)H_B]$, where $H_B=\omega_{s}\sigma_{ss}^{(2)}+\omega_{0}\sigma_{ee}^{(2)}$ is the free Hamiltonian of the QB and $\rho_B(t)$ is its density matrix. For the system described in Sec.~I, $\rho_B(t)$ can be constructed from the dynamical equations in Eqs.~(\ref{eqs2})-(\ref{eqs7}). In the basis $\{\vert g_2 \rangle,\vert s_2 \rangle,\vert e_2 \rangle\}$, the matrix representations of the free Hamiltonian $H_B$ and the QB density matrix $\rho_B(t)$ are given by
	\begin{equation}\label{eqs71}
	H_B
	=
	\renewcommand{\arraystretch}{1}
	\begin{bmatrix}
	0 & 0 & 0\\
	0 & \omega_s & 0\\
	0 & 0 & \omega_0
	\end{bmatrix}, ~~
	\rho_B (t)=
	\renewcommand{\arraystretch}{1}
	\begin{bmatrix}
	1-P_{s2}(t)-|c_{e2}(t)|^2 & 0 & 0\\
	0 & P_{s2}(t) & 0\\
	0 & 0 & |c_{e2}(t)|^2
	\end{bmatrix}.
	\end{equation}
	As shown in Fig.~\ref{fig.S2} (c) and Fig.~\ref{fig.S2} (e), under the optimal coupling regime, the population of the excited state $\vert e_2\rangle$ remains negligible, i.e., $|c_{e2}(t)|^2\approx 0$, indicating that $\vert e_2\rangle$ acts primarily as an auxiliary intermediate state during the coherent population transfer. Consequently, the metastable state $\vert s_2\rangle$ serves as the primary energy-storage state of the QB. Substituting Eq.~(\ref{eqs71}) into the definition of the stored energy, we obtain
	\begin{equation}\label{eqs72} 
	\mathcal{E}(t)=\mathrm{Tr}[\rho_B(t)H_B]=\omega_0|c_{e2}(t)|^2+\omega_s P_{s2}(t)\approx \omega_s P_{s2}(t),
	\end{equation}
	and the charging power is also computed as
	\begin{equation}\label{eqs73} 
	\mathcal{P}(t)=\mathcal{E}(t)/t=[\omega_0|c_{e2}(t)|^2+\omega_s P_{s2}(t)]/t\approx \omega_s P_{s2}(t)/t.
	\end{equation}
	Besides, the definition of ergotropy is given by $\mathcal{W}(t)=\mathrm{Tr}[\rho_B(t)H_B]-\mathrm{Tr}[\tilde{\rho}_B(t)H_B]$, where $\tilde{\rho}_B(t)=\sum_n r_n(t)\vert \varepsilon_n\rangle\langle \varepsilon_n\vert$ denotes the passive state, where $r_n(t)$ are the eigenvalues of $\rho_B(t)$ arranged in descending order, while $\vert \varepsilon_n\rangle$ are the eigenstates of $H_B$ with the corresponding eigenvalues $\varepsilon_n$ arranged in ascending order.  Since $H_B$ and $\rho_B(t)$, both are diagonal matrices, the matrix representation of the passive state can be readily solved, i.e.,
	\begin{equation}\label{eqs74} 
	\tilde{\rho}_B(t)
	\approx
	\renewcommand{\arraystretch}{1}
	\begin{bmatrix}
	P_{s2}(t) & 0 & 0\\
	0 & 1-P_{s2}(t) & 0\\
	0 & 0 & 0
	\end{bmatrix}~\mathrm{for}~ P_{s2}(t)>\dfrac{1}{2},~~ \tilde{\rho}_B(t)
	\approx
	\renewcommand{\arraystretch}{1}
	\begin{bmatrix}
	1-P_{s2}(t) & 0 & 0\\
	0 & P_{s2}(t) & 0\\
	0 & 0 & 0
	\end{bmatrix}~\mathrm{for}~ P_{s2}(t)<\dfrac{1}{2},
	\end{equation}
	By plugging Eq. (\ref{eqs74}) into the definition of ergotropy, we have
	\begin{equation}\label{eqs75} 
	\mathcal{W}(t)=\mathrm{Tr}[\rho_B(t)H_B]-\mathrm{Tr}[\tilde{\rho}_B(t)H_B]\approx \omega_s[2P_{s2}(t)-1]\Theta(P_{s2}(t)-\frac{1}{2}).
	\end{equation}

During the charging process, the charging efficiency is governed not only by the efficiency of population transfer from the charger to the QB, but also by the intrinsic energy loss arising from the energy mismatch between the excited state $\vert e_2\rangle$ and the metastable storage state $\vert s_2\rangle$. Thus, even when the population is perfectly transferred to the QB, part of the input energy may be lost during the subsequent transfer from $\vert e_2\rangle$ to $\vert s_2\rangle$. We therefore define the charging efficiency as
	\begin{equation}\label{eqs76} 
	\eta(t)=\dfrac{\mathcal{W}(t)}{\omega_0}\approx \dfrac{\omega_s}{\omega_0}[2P_{s2}(t)-1]\Theta(P_{s2}(t)-\frac{1}{2}).
	\end{equation}

\section{IX. Nonreciprocal Interaction and Quantum Charging in a non-chiral  waveguide system}

In addition to chiral coupling in waveguides, nonreciprocal interactions between the charger and the QB can also be realized in nonchiral waveguides, both in the Markovian \cite{PhysRevX.5.021025} and non-Markovian regimes \cite{fwdy-lccn}. Such nonreciprocity originates from the interference between coherent and dissipative interactions between the charger and the QB, whose relative strengths can be appropriately balanced to achieve directional coupling.
In this section, we employ this mechanism to realize nonreciprocal interactions in a nonchiral waveguide and explore its application to efficient remote quantum charging. Specifically, we consider a three-level QB that is remotely charged and subsequently operates in a bidirectional acoustic waveguide. By introducing an additional coherent interaction between the charger and the QB with step-like modulation, the Hamiltonian of the system can be expressed as

\begin{eqnarray}\label{eqs77} 
\mathcal{H} &=& \sum_{\alpha=r,l}\int_{-\infty}^{+\infty} dk'_{\alpha}  \omega_{k'_{\alpha}}  c_{k'_{\alpha}}^{\dagger} c_{k'_{\alpha}}+\omega'_0\sigma_{ee}^{(1)} +\omega'_0\sigma_{ee}^{(2)} +\omega'_{s}\sigma_{ss}^{(2)} +\sum_{j=1}^2 \sum_{\alpha=r,l}[\int_{-\infty}^{+\infty} dk'_{\alpha} g'_{ j}c_{k'_{\alpha}} e^{ik'_{\alpha}x_j}\sigma_{eg}^{(j)}  +\mathrm{H.c.}]\nonumber \\&&+[J(t)\sigma_{eg}^{(1)}\sigma_{ge}^{(2)} +\mathrm{H.c.}],
\end{eqnarray}
where $\omega_{k'_{\alpha}}$ denotes the frequency of the propagating phonon mode with wave vector $k'_{\alpha}$, and $c_{k'_{\alpha}}^{\dagger}$ ($c_{k'_{\alpha}}$) is the bosonic creation (annihilation) operator for the corresponding waveguide mode.  
$\omega_0'$ denotes the transition frequency between $\lvert g_j\rangle$ and $\lvert e_j\rangle$, with the associated phonon wave vector $k'_0$ in the waveguide, while $\omega_s'$ represents the energy of the metastable state $\lvert s_2\rangle$. 
$g_j'$ characterizes the coupling strength between the charger (QB) and the acoustic waveguide. 
$J(t)$ describes the strength of the direct coherent interaction between the charger and the QB. 
Following a procedure similar to the previous derivation,  the dynamical equations of the system can be obtained as

\begin{equation}\label{eqs78}
\begin{aligned}
&\dfrac{dc_{e1}(t)}{dt}=-\dfrac{\Gamma'_{1}}{2}c_{e1}(t)-\dfrac{\Gamma'_{12}}{2}e^{i\phi'}c_{e2}(t-\tau')\Theta(t-\tau')-iJ(t)c_{e2}(t),\\
&\dfrac{dc_{e2}(t)}{dt}=-\dfrac{\Gamma'_{2}+\Gamma'_{es}}{2}c_{e2}(t)-\dfrac{\Gamma'_{12}}{2}e^{i\phi'}c_{e1}(t-\tau')\Theta(t-\tau')-iJ^*(t)c_{e1}(t),
\end{aligned}
\end{equation}
where $\Gamma'_{j}=4\pi (g'_{j})^2/v'_g$,   $\Gamma'_{12}=\sqrt{\Gamma'_{1}\Gamma'_{2}}$,   $\phi'=k'_0(x_2-x_1)$, $\tau'=(x_2-x_1)/v'_g$. $v'_g$ is the phonon group velocity. In order to approximately maintain the synchronization of coherent interaction and dissipative interaction, we adopt a specific form as $J(t)=J\Theta(t-\tau')$.

For the case $\tau = 0$ and $\phi' = 0$, Eq.~\eqref{eqs78} simplifies to:
\begin{equation}\label{eqs79}
\begin{aligned}
&\dfrac{dc_{e1}(t)}{dt}=-\dfrac{\Gamma'_{1}}{2}c_{e1}(t)-(\dfrac{\Gamma'_{12}}{2}+iJ)c_{e2}(t),\\
&\dfrac{dc_{e2}(t)}{dt}=-\dfrac{\Gamma'_{2}+\Gamma'_{es}}{2}c_{e2}(t)-(\dfrac{\Gamma'_{12}}{2}+iJ^*)c_{e1}(t).
\end{aligned}
\end{equation}
When $J = i\Gamma'_{12}/2$ is chosen, a nonreciprocal interaction between the charger and the QB can be realized. In this regime, for both chiral and nonchiral waveguides, the effective interaction strength is twice that of the reciprocal case. This enhancement significantly accelerates the charging process and improves its efficiency.
However, when $\tau \neq 0$, achieving perfect nonreciprocity becomes challenging. This is because the amplitudes $c_{ej}(t-\tau)$ and $c_{ej}(t)$ are generally mismatched at $t=\tau$, which prevents exact cancellation of the backward coupling. Consequently, the coupling in a given direction can only be approximately suppressed by properly tuning the parameter $J$.

\bibliography{SupplementalBibliography}